\documentclass{article}

\usepackage{microtype}
\usepackage{graphicx}
\usepackage{subfigure}
\usepackage{booktabs}
\usepackage{array}
\usepackage{multirow}
\usepackage{amsmath}
\usepackage{amssymb}
\usepackage{xcolor}
\usepackage{xspace}
\usepackage{algorithm}
\usepackage[noend]{algorithmic}
\usepackage{xurl}  %
\usepackage[hypertexnames=false]{hyperref}

\usepackage[accepted]{mlsys2025}
\makeatletter\renewcommand{\Notice@String}{}\makeatother
\makeatletter
\renewcommand{\printAffiliationsAndNotice}[1]{%
\stepcounter{@affiliationcounter}%
{\let\thefootnote\relax\footnotetext{\hspace*{-\footnotesep}#1%
\forloop{@affilnum}{1}{\value{@affilnum} < \value{@affiliationcounter}}{ %
\textsuperscript{\arabic{@affilnum}}\csname @affilname\the@affilnum\endcsname}.
Correspondence to: \mlsyscorrespondingauthor@text.}}}
\makeatother
\AtBeginDocument{\hypersetup{pdfsubject={}}}

\newcommand{\sys}{\textmu Smith\xspace}

\newcommand{\us}{\,\textmu s\xspace}
\newcommand{\ms}{\,ms\xspace}
\newcommand{\tps}{\,tok/s/user\xspace}
\newcommand{\x}{$\times$\xspace}
\xspaceaddexceptions{\x}
\newcommand{\dsv}{DeepSeek-V4.1-Flash\xspace}
\newcommand{\glm}{GLM-5.3\xspace}
\newcommand{\glmf}{GLM-5.3-Flash\xspace}
\newcommand{\kimi}{Kimi-K3\xspace}

\newcommand{\dsvOneX}{1.42\xspace}  %
\newcommand{\dsvAggFrontTopConc}{28\xspace}  %
\newcommand{\dsvFrontX}{1.09--16.0\xspace}  %
\newcommand{\dsvAggFrontX}{1.48--3.4\xspace}  %
\newcommand{\dsvPdFrontX}{1.09--2.7\xspace}  %
\newcommand{\qwenOneX}{1.53\xspace}  %
\newcommand{\qwenFrontX}{2.1--9.9\xspace}  %
\newcommand{\qwenAggFrontX}{2.1--5.2\xspace}  %
\newcommand{\minimaxOneEngine}{Dynamo + vLLM\xspace}  %
\newcommand{\minimaxOneX}{1.70\xspace}  %
\newcommand{\minimaxFrontX}{2.2--12.7\xspace}  %
\newcommand{\minimaxPdFrontX}{1.70\xspace}  %
\newcommand{\kimiOneX}{1.63\xspace}  %
\newcommand{\kimiFrontX}{1.29--2.4\xspace}  %
\newcommand{\kimiAggFrontX}{1.26\xspace}  %
\newcommand{\kimiPdFrontX}{1.48--2.3\xspace}  %
\newcommand{\glmOneX}{1.70\xspace}  %
\newcommand{\glmFrontX}{1.30--3.4\xspace}  %
\newcommand{\glmPdFrontX}{1.25--3.4\xspace}  %
\newcommand{\museOneEngine}{SGLang\xspace}  %
\newcommand{\museOneX}{1.19\xspace}  %
\newcommand{\museFrontX}{1.67--3.3\xspace}  %
\newcommand{\museAggFrontX}{1.67--3.3\xspace}  %
\newcommand{\frontRecords}{83\xspace}  %
\newcommand{\frontGPUsMin}{1\xspace}  %
\newcommand{\frontGPUsMax}{56\xspace}  %
\newcommand{\frontMaxX}{16.0\xspace}  %
\newcommand{\allOneX}{1.42--1.70\xspace}  %
\newcommand{\allOneMaxX}{1.70\xspace}  %
\newcommand{\caseDsvTtftOurs}{17.5\xspace}  %
\newcommand{\caseDsvTtftBase}{12.4\xspace}  %
\newcommand{\caseMmEveryIntvtyFrom}{183.2\xspace}  %
\newcommand{\caseMmEveryTtftFrom}{3.8\xspace}  %
\newcommand{\caseMmEveryEndFrom}{14.1\xspace}  %
\newcommand{\caseMmEveryIntvtyTo}{205.7\xspace}  %
\newcommand{\caseMmEveryTtftTo}{7.3\xspace}  %
\newcommand{\caseMmEveryEndTo}{16.7\xspace}  %
\newcommand{\caseMmLaneIntvty}{829.5\xspace}  %
\newcommand{\caseMmLaneTtft}{14.0\xspace}  %
\newcommand{\caseMmTtftBase}{5.5\xspace}  %
\newcommand{\caseMmIntvtyBase}{336.8\xspace}  %
\newcommand{\hOneX}{1.85\xspace}  %
\newcommand{\hFrontX}{3.3--5.6\xspace}  %
\newcommand{\aOverHX}{0.91--1.72\xspace}  %
\newcommand{\aOverHMax}{1.72\xspace}  %
\newcommand{\accRuns}{163\xspace}  %
\newcommand{\accMinOurs}{96.7\xspace}  %
\newcommand{\accMaxBelow}{0.6\xspace}  %
\newcommand{\accMeanBelow}{0.2\xspace}  %
\newcommand{\accBaseSpan}{1.2\xspace}  %
\newcommand{\fusionBaseKernels}{30\xspace}  %
\newcommand{\fusionBaseDram}{24\xspace}  %
\newcommand{\fusionOursKernels}{17\xspace}  %
\newcommand{\fusionOursDram}{30\xspace}  %
\newcommand{\fusionFewer}{13\xspace}  %

\xspaceaddexceptions{\us \ms \% \,}

\newcommand{\vllmStepMs}{5.57\xspace}  %
\newcommand{\vllmKernels}{1,576\xspace}  %
\newcommand{\dsvOursStepMs}{3.71\xspace}  %
\newcommand{\oursKernels}{603\xspace}  %
\newcommand{\dsvSyncSavePct}{15\%\xspace}  %

\newcommand{\aBuildWithin}{a day\xspace}  %
\newcommand{\aFrontWithin}{3 days\xspace}  %

\newcommand{\glmFusedSlowerUs}{244\xspace}  %

\newcommand{\caseDsvStepPct}{29\xspace}  %
\newcommand{\caseDsvDays}{16\xspace}  %
\newcommand{\caseDsvGpuHours}{7,971\xspace}  %
\newcommand{\caseOrderSave}{125\xspace}  %
\newcommand{\caseAdmissionSave}{30.3\xspace}  %
\newcommand{\caseBoundedGain}{35\xspace}  %
\newcommand{\caseBoundedLoss}{20\xspace}  %
\newcommand{\caseIoTput}{13\xspace}  %
\newcommand{\caseEncodeBefore}{130\xspace}  %
\newcommand{\caseEncodeAfter}{7\xspace}  %
\newcommand{\caseFatCost}{68\xspace}  %
\newcommand{\casePrefetchSave}{57\xspace}  %
\newcommand{\caseHeadSave}{70.8\xspace}  %
\newcommand{\caseHeadSlowdown}{1.7\xspace}  %
\newcommand{\caseBoundedLowC}{128\xspace}  %
\newcommand{\caseBoundedHighC}{256\xspace}  %
\newcommand{\caseSameBaseP}{258\xspace}  %
\newcommand{\caseSameOursP}{352\xspace}  %
\newcommand{\foundVersions}{714\xspace}  %
\newcommand{\foundStepMin}{57\xspace}  %
\newcommand{\foundStepMax}{87\xspace}  %
\newcommand{\glmMapPathUs}{4,605\xspace}  %
\newcommand{\glmMapMoeUs}{1,991\xspace}  %
\newcommand{\agentxSessions}{393\xspace}  %
\newcommand{\agentxMeanInput}{219K\xspace}  %
\newcommand{\agentxMeanOutput}{1.1K\xspace}  %

\mlsystitlerunning{\textmu Smith: An Agentic Factory for the Fastest Specialized LLM Serving Engines}

\begin{document}

\twocolumn[
\mlsystitle{\textmu Smith: An Agentic Factory for the Fastest\texorpdfstring{\\}{} Specialized LLM Serving Engines}

\mlsyssetsymbol{equal}{*}

\begin{mlsysauthorlist}
\mlsysauthor{Yaoyao Ding}{equal,nvidia}
\mlsysauthor{Qidong Su}{equal,nvidia,toronto}
\mlsysauthor{Baorun Mu}{nvidia,toronto}
\mlsysauthor{Yang Hu}{nvidia}
\mlsysauthor{Zihao Ye}{nvidia}
\mlsysauthor{Caitlin Wang}{nvidia}
\mlsysauthor{Junru Shao}{nvidia}
\mlsysauthor{Shang Wang}{nvidia,toronto}
\mlsysauthor{Gennady Pekhimenko}{nvidia,toronto}
\end{mlsysauthorlist}

\mlsysaffiliation{nvidia}{NVIDIA}
\mlsysaffiliation{toronto}{University of Toronto}

\mlsyscorrespondingauthor{Yaoyao Ding}{yaoyaod@nvidia.com}
\mlsyscorrespondingauthor{Qidong Su}{qidongs@nvidia.com}

\mlsyskeywords{LLM serving, coding agents, CUDA graphs, GPU kernels, Pareto frontier}

\vskip 0.3in

\begin{abstract}

Software engineering has long been organized around the scarcity of human expert effort,
which naturally leads to generality and modularity that split systems into abstraction layers. %
As a prime example, general-purpose LLM serving engines such as vLLM and SGLang are split into 
 reusable components (e.g., kernels, the model executor and the scheduler) to support many models, hardware and use cases from the same codebase.
Yet peak performance requires specialization across the boundaries, %
and general-purpose engines leave much performance on the table. %
In this work, we show that coding agents resolve this tension by circumventing the underlying scarcity of human expert effort.
Provided the right guidance, agents can build a specialized serving engine from scratch for a given model, hardware and use case, applying optimizations exhausting to humans, such as sophisticated kernel fusion and overlap.
We propose \sys, a serving engine factory that contains the engine building blocks and optimization methodology for the agents.
In \sys, each serving step is an explicit graph of kernels compiled from source, such that the agents control how each kernel is implemented, which kernels are fused and how they overlap.
The agents then optimize the engine iteratively and log every trial to guide later exploration.
In our experiments with six models on NVIDIA GB300, the agent-built specialized engines outperform the best published vLLM, SGLang and TensorRT-LLM results along the whole Pareto frontier.
They deliver up to \frontMaxX\x as much throughput per GPU at equal per-user speed and serve a single user up to \allOneMaxX\x faster.
\sys also covers deployments that general-purpose engines do not support.
For \dsv on the older NVIDIA A100, within \aFrontWithin, the agents built an engine that delivers up to \aOverHMax\x the throughput per GPU of the best published vLLM results on the newer NVIDIA H100.
These results herald an agentic future where specialized serving engines are ``made-to-order'' with astonishing performance compared to today's general-purpose engines.
\end{abstract}
]

\printAffiliationsAndNotice{\mlsysEqualContribution}

\section{Introduction}
\label{sec:intro}

For decades, the scarcest resource in building software has been the time of human experts.
Engineers therefore follow principles such as generality and modularity to build software in abstraction layers and reuse them across many use cases.
For example, large language model (LLM) serving engines such as vLLM~\cite{kwon2023vllm}, SGLang~\cite{zheng2024sglang} and TensorRT-LLM~\cite{trtllm} are built this way: each is a general-purpose engine that serves many models, hardware, and use cases from a single codebase.
A typical layering enables different models to reuse a common set of kernels from kernel libraries (e.g., FlashInfer~\cite{ye2025flashinfer}, FlashMLA~\cite{flashmla2025}, 
DeepGEMM~\cite{deepgemm2025}).
A new model reuses existing kernels, and a faster kernel speeds up every model using it, with no change to model code.
\enlargethispage{-\baselineskip}%
\begin{figure*}[t]
  \centering
  \includegraphics[width=\textwidth]{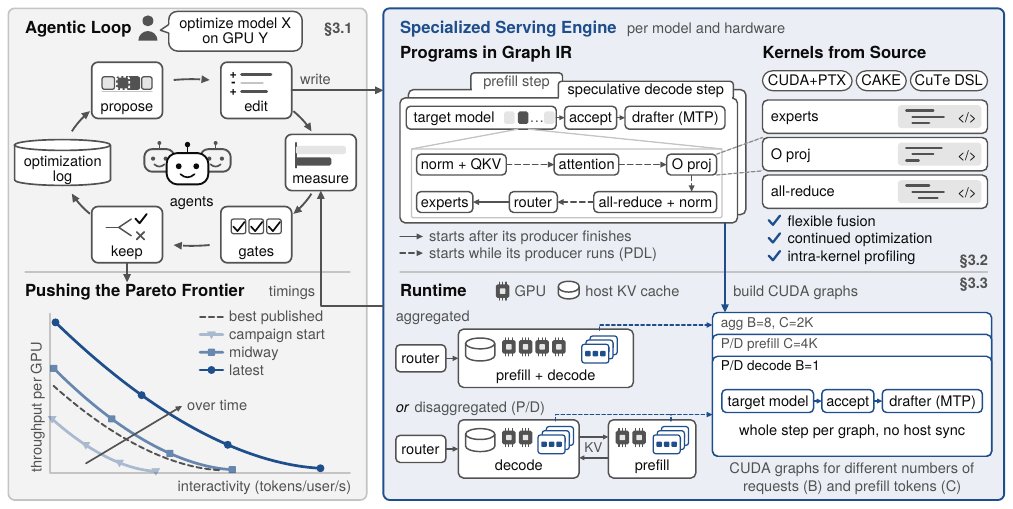}
  \vspace{-15pt}  %
  \caption{\sys overview. Agents pursue a human's goal in a loop (top left, \S\ref{sec:agents}): they propose a direction, edit the engine, and keep the change only if it passes the correctness gates and makes the engine faster. An optimization log records every direction they try, so later proposals reuse what worked and avoid what failed. Kept changes push out the whole Pareto frontier over time (bottom left). The serving engine (right) is built for one model and hardware. In its upper half (\S\ref{sec:harness-program}), agents write prefill and decode as programs in a graph IR, whose nodes are kernels written from source. The program shown is a speculative decode step: the target model verifies the drafted tokens, and an MTP drafter proposes new ones. Each edge decides when the next kernel may start. In the lower half (\S\ref{sec:harness-serving}), the runtime builds CUDA graphs from each program, one for each number of requests (B) and prefill tokens (C), each holding a whole serving step with no host synchronization. With them, it serves the engine aggregated or disaggregated (P/D), and it reports node timings to the loop.}
  \label{fig:overview}
  \vspace{-8pt}%
\end{figure*}
\begin{figure}[!h]
  \centering
  \includegraphics[width=\columnwidth]{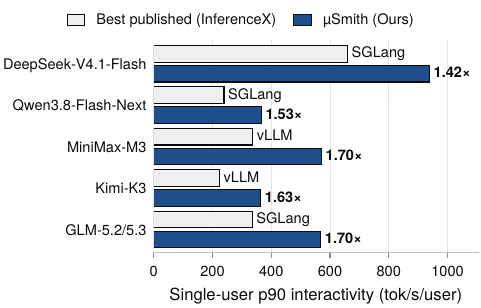}
  \vspace{-13pt}  %
  \caption{Single-user p90 interactivity on GB300: \sys's most interactive run against the InferenceX record, both on the same number of GPUs. Bold numbers give our speedup.}
  \label{fig:c1}  %
  \vspace{-12pt}%
\end{figure}

Unfortunately, this generality and modularity come with a significant cost: a general-purpose serving engine is rarely the fastest for any particular use case.
How fast an engine serves a model depends on choices across abstraction layers: how each kernel is implemented,
how kernels are fused and overlapped, how the model is parallelized across
GPUs~\cite{shoeybi2019megatron,lepikhin2021gshard,dean2012distbelief}, and whether prefill and decode share GPUs
(\emph{aggregated} serving) or run on separate ones (\emph{disaggregated}
serving~\cite{zhong2024distserve,patel2024splitwise}).
The best choices differ across models, hardware, and traffic loads, 
but a reusable abstraction layer must work reasonably well for all of them.
For example, an attention kernel shared by many models ships as a standalone kernel: it must handle every model's input shapes and run beside whatever kernels each model places around it, so it can neither be designed for one model's shapes nor 
exploit all fusion opportunities for that particular model.
These compromises add up across kernels and abstraction layers, so a general-purpose serving engine trades performance for reuse across use cases.
Coding agents have the potential to change this trade-off.
Prior works have shown that agents can write fast GPU kernels~\cite{ouyang2025kernelbench,baronio2025kevin,li2026cudal1,zhang2026accelopt} and tune serving recipes~\cite{yeon2026inferencebench}.
In this paper, we take the next step and enable agents to build a serving engine from scratch. 
Such an engine serves one particular model, hardware and traffic load, so it is free to exploit optimizations across abstraction layers for this use case, thus unlocking the full potential for performance improvement.

The following concrete example shows how much faster a specialized engine can be.
With vLLM, which is already well-tuned for \dsv~\cite{deepseek2026v4,deepseek2026v41flash}, one serving step on four NVIDIA GB300 GPUs runs \vllmKernels kernels per GPU in \vllmStepMs\ms; in contrast, the specialized engine built by our agents runs it with \oursKernels kernels in \dsvOursStepMs\ms (\S\ref{sec:case-c1}).
The agents achieve the improvement by fusing numerous neighboring kernels into one, writing cross-GPU communication into compute kernels instead of calling NCCL~\cite{nccl}, %
and coordinating kernel overlaps based on the model architecture and hardware constraints. 
A general-purpose engine would find these optimizations hard to adopt without breaking its layered abstractions, and even where possible, each set of optimizations would serve only one model, which in effect turns a general-purpose engine into a specialized one (\S\ref{sec:port}).
  
In this work, we present \sys, a serving engine factory for the agents to build specialized serving engines for each model, hardware and traffic load.
The agents control the implementation end to end,
from the placement of the prefill and decode stages and the parallelism scheme down to writing, fusing and overlapping the kernels. %
Each engine is built in two stages (Figure~\ref{fig:overview}).
In the first stage, the agents write the prefill and decode steps as programs in a graph intermediate representation (IR).
Nodes in the graph represent kernels that are written from source, while typed edges represent their dependencies: an edge's type decides whether the next kernel waits for its producer to finish or overlaps with it.
In the second stage, the agents use \sys's runtime to build a CUDA graph from each program of the graph IR.
Each CUDA graph holds a whole serving step (including the speculative decoding drafter) and is packaged into the serving engine.
The agents optimize each engine in an agentic loop, as a \emph{campaign} towards one goal that humans set, such as pushing out one model's Pareto frontier~\cite{pareto1906manuale} on one kind of hardware.
A change stays only if it makes the engine faster and passes correctness checks.
The agents record every direction they try, such that, for later campaigns, the agents learn from their past experience.

Across six models on NVIDIA GB300, the agent-built specialized engines reach Pareto frontiers above the best vLLM, SGLang and TensorRT-LLM results published for the AgentX benchmark~\cite{agentx_method}, with up to \frontMaxX\x the throughput per GPU at equal interactivity (\S\ref{sec:frontier}).
They also serve a single user up to \allOneMaxX\x faster (Figure~\ref{fig:c1}).
On NVIDIA H100, the specialized engine built for \dsv delivers \hFrontX\x the throughput per GPU of the best published vLLM results (\S\ref{sec:eval-hardware}).
No general-purpose engine runs \dsv on the older NVIDIA A100, yet within \aFrontWithin, the agents built a specialized engine that delivers up to \aOverHMax\x the throughput per GPU of the best published vLLM results on the newer NVIDIA H100.

Our work on \sys makes three major contributions:
\begingroup\setlength\topsep{2pt}\setlength\partopsep{0pt}
\begin{itemize}
  \setlength\itemsep{0pt}\setlength\parsep{0pt}
  \item An approach and methodology in which coding agents build a specialized serving engine from scratch for each model and hardware, and push out its Pareto frontier in an agentic loop that optimizes 
  the entire engine
  (\S\ref{sec:agents}).
  \item The serving engine factory, \sys, which contains the agentic loop and the building blocks, such as the graph IR and the runtime, enabling the community to build ``made-to-order'' serving engines too. %
  \item To the best of our knowledge, the first demonstration that agent-built engines outperform vLLM, SGLang and TensorRT-LLM on leading LLMs across the whole Pareto frontier, and an \emph{analysis} of their optimizations
  and why they do not fit general-purpose engines (\S\ref{sec:found}).
\end{itemize}
\endgroup

\section{Background}
\label{sec:background}
\hyphenation{Semi-Analysis Infer-ence-X}

\subsection{Serving a Language Model}
\label{sec:bg-serving}

A large language model (LLM) is a stack of %
many attention and feed-forward layers~\cite{vaswani2017attention}.
To scale its capacity, a \emph{mixture-of-experts} (MoE) model~\cite{shazeer2017moe,fedus2022switch} splits each feed-forward network into many \emph{experts} and routes each token to only a few of the experts.
The model generates tokens one at a time, and attention reads the keys and values of all earlier tokens. %
An engine stores the keys and values of earlier tokens in a \emph{key-value (KV) cache}, often in pages~\cite{kwon2023vllm}. %
A later request whose prompt shares a prefix with an earlier request reuses that prefix's KV cache too~\cite{zheng2024sglang}.
  
An engine runs the model in \emph{serving steps}, each of which is one forward pass over a batch of requests.
A \emph{prefill step} fills the KV cache from the prompt tokens, and a \emph{decode step} reads the weights and the KV cache to produce each request's next token.
\emph{Speculative decoding}~\cite{leviathan2023speculative,chen2023speculativesampling} lets a decode step commit several tokens per request.
A small \emph{drafter}, which can be the model's multi-token-prediction (MTP) layer~\cite{gloeckle2024mtp,deepseekai2024deepseekv3} or a separate model~\cite{li2025eagle3,cheng2026dspark,chen2026dflash}, proposes a few tokens, and the \emph{target} model keeps the longest prefix it agrees with plus one token of its own.
The mean number of tokens it commits per request is the \emph{acceptance length}.

Prefill and decode stress the hardware differently: prefill is bound by compute, while decode is bound by memory bandwidth, so each favors a different way to parallelize the model across GPUs.
\emph{Aggregated} serving runs both on the same set of GPUs, while \emph{prefill-decode (P/D) disaggregation} runs them on separate sets of GPUs and moves each request's KV cache between them~\cite{zhong2024distserve,patel2024splitwise,qin2025mooncake}.
A \emph{deployment} fixes a set of configurations, such as aggregated or P/D disaggregated serving, the number of servers of each kind, how each server parallelizes the model, and how many tokens its drafter proposes.

\subsection{Agentic Benchmark and Performance Metrics}
\label{sec:bg-agentx}

\paragraph{Benchmark.}
SemiAnalysis's AgentX benchmark~\cite{agentx_method} replays \agentxSessions agentic sessions recorded from Claude Code~\cite{anthropic_claudecode,agentx_traces}.
SemiAnalysis publishes the results of many serving engines on AgentX at its InferenceX site~\cite{inferencex}.
A \emph{session} is one agent's complete execution of one task, including the subagents it spawns, with one request per turn~\cite{agentx_faq}.
In each turn, the agent resends the whole conversation so far.
Thus, an average request carries about \agentxMeanInput input tokens, almost all of them sent before.
However, the average response contains only about \agentxMeanOutput output tokens~\cite{agentx_traces,zhu2026tracelab}.
Thus, a serving engine should keep each conversation's KV cache across turns and tool calls~\cite{abhyankar2024infercept} in the GPU memory.
When approaching the GPU memory capacity, the serving engine can offload the KV cache to host memory and later prefetch it as needed~\cite{gao2024cachedattention,sglang_hicache}.
A request router routes each turn to the server that holds the KV cache from the earlier turns of the same session~\cite{srivatsa2025preble,qin2025mooncake,sglang_v04,dynamo_router}.

\paragraph{Performance metrics.}
Each AgentX \emph{run} measures one deployment at a fixed concurrency, which is the number of sessions being served concurrently, on two metrics~\cite{agentx_method}.
The x-axis of AgentX's plots shows the \emph{interactivity}, which is the rate at which one user receives output tokens: the reciprocal of the %
inter-token latency.
The inter-token latency is calculated by dividing the time from receiving a request's first output token to its last by the number of output tokens.
Thus, the measurement excludes the \emph{time to first token} (TTFT).
The y-axis shows \emph{throughput per GPU}, which divides the \emph{number of all input and output tokens} of the run by the \emph{timespan} and the \emph{total number of GPUs} of the deployment.
Raising the concurrency trades interactivity for throughput.
Runs that no other run beats on both metrics form the Pareto \emph{frontier}; at equal interactivity, the better engine delivers more throughput per GPU.
Both metrics also depend on the drafter's acceptance length, so to compare serving engines alone, AgentX \emph{simulates acceptance} at a reference length for each model and number of draft tokens.

\subsection{Executing Kernels on GPUs}
\label{sec:bg-cuda}

An engine runs each serving step on the GPU as a sequence of \emph{kernels}.
A kernel runs as thread blocks spread over the GPU's streaming multiprocessors (SMs).
Kernels are issued to \emph{CUDA streams}: kernels on one stream run in launch order,
while kernels on different streams may run concurrently and share the SMs.
Launching each kernel from the host takes time,
so general-purpose serving engines conventionally capture the sequence of kernel launches once as a \emph{CUDA graph}~\cite{nvidia_cudagraphs}, then replay the CUDA graph to skip the launch overhead.
  
In a CUDA graph, three techniques further cut the cost of kernel boundaries.
\emph{Fusion} merges neighboring kernels, so their intermediate results stay in registers and shared memory instead of making a round trip through the GPU's off-chip memory (HBM).
\emph{Programmatic dependent launch} (PDL)~\cite{nvidia_pdl}  
relaxes the boundary between producer and consumer kernels.
While the producer kernel is still running, the consumer kernel may start to do the work that does not depend on the producer (e.g., loading the weights) and then wait for the producer's output to be ready.
Each thread block of the consumer kernel can also poll
the data tiles that it consumes from the producer's output
(Lamport-style synchronization,~\citealp{lamport1977proving,shen2026microsecond}) and proceed immediately when ready.
These techniques enable \emph{fine-grained synchronization}: each thread block waits only for the data it needs.

In addition, fine-grained synchronization can extend across GPUs, even though inter-GPU communication is often implemented as standalone kernels (e.g., NCCL's all-reduce~\cite{nccl}).
GPUs connected by NVLink can map each other's memory, so a kernel on one GPU can read and write another GPU's memory directly (\emph{peer memory access}).
With peer memory access, communication can instead be fused into computation: a compute kernel writes its partial results into the buffers on other GPUs where consumer kernels poll the partial results~\cite{pati2024t3,chang2024flux,zheng2025tilelink,zhang2025comet,deepgemm2025,sul2026parallelkittens}.

\section{System Design}
\label{sec:design}
\label{sec:harness}
\sys uses coding agents to build a fast serving engine for each model and hardware.
It provides an agentic loop (\S\ref{sec:agents}) and two building blocks for engines: a graph IR (\S\ref{sec:harness-program}) and a runtime (\S\ref{sec:harness-serving}). Figure~\ref{fig:overview} shows how the loop uses them to build each engine.
In the loop, a human sets the goal, and a coordinator agent keeps optimizing the engine across traffic loads, spawning subagents to do the work.
Each engine is built in two stages.
In the first stage, the agents write each serving step, including the target model and the drafter for speculative decoding, as a program in the graph IR.
In the second stage, the runtime builds a CUDA graph from each IR program, and the agents assemble these graphs into an aggregated or disaggregated serving deployment.
The graph IR lets the agents see and change everything that a serving step runs, even across the abstraction layers that a general-purpose engine keeps fixed.
It follows one design principle to this end: the graph is explicit, and every kernel in it is compiled from source.
From a program, the agents read which kernels run, in what order and what each waits for.
With every kernel's source, they can make specialized optimizations: tune a kernel for the model's shapes, fuse two kernels, overlap two kernels, or write communication into a kernel.

\subsection{Agentic Loop}
\label{sec:agents}
Coding agents can now undertake large software projects, such as an entire serving engine, rather than only individual kernels.
In \sys, agents build each engine in a \emph{campaign}.
A coordinator agent leads the campaign and spawns subagents for individual tasks.
A campaign targets one model on one kind of hardware, and its goal is to push the Pareto frontier of throughput per GPU versus interactivity for that model-hardware pair as far as possible.
Each point on the frontier may use its own specialized deployment: aggregated or disaggregated, on any number of GPUs within the campaign's budget, with any parallelism.
Before the campaign starts, a human states the goal in natural language, such as ``\textbf{optimize model X on GPU Y}''.
Such a short goal leaves many details open, so the coordinator clarifies them with the human and writes the full goal into a file, \texttt{GOAL.md}.
The file specifies the model, the hardware, the campaign's GPU budget, the benchmark, 
and the numerical and correctness gates.
Writing these down fixes the definition of success for the whole campaign, because an agent that judges its own success may redefine it or optimize for the wrong metric~\cite{lange2025robustkbench}.
Given this file, the coordinator works autonomously toward the goal, without a human prompting each step.
A campaign spans days, far beyond the coordinator's context window, so its context is compacted many times.
To keep the work continuous, \texttt{GOAL.md} also directs the coordinator to maintain its plan and progress in \texttt{STATUS.md}, which it rereads after each compaction to resume where it left off.
Another file, \texttt{LOOP.md}, defines the steps that the coordinator follows in each iteration.

Within a campaign, the coordinator improves its engine iteratively, following the loop of Figure~\ref{fig:overview}.
In each iteration, it \textbf{proposes} one or more directions, drawing on what earlier iterations learned and on profiling where the time goes.
It then tries the directions in parallel, each in its own subagent, on the GPUs that the campaign may use.
Each subagent \textbf{edits} the engine to implement its direction and \textbf{measures} the change to check that it is faster: on a whole serving step, or with a full benchmark run when the change affects scheduling or deployment.
A faster change can still be wrong, so it must also pass the correctness \textbf{gates}: kernel tests, a smoke test on the real checkpoint, a review by a fresh subagent, and at milestones the full benchmark and its accuracy gate.
The coordinator \textbf{keeps} a change that is faster and passes the gates, and drops it otherwise.
Either way, it records the direction in an \textbf{optimization log}, \texttt{TACTICS.md}: the optimizations that worked, and the lessons of those that failed.
Later proposals read the log to reuse what worked and avoid what failed, and so do new campaigns.
Over time, kept changes push out the whole frontier, as the bottom left of Figure~\ref{fig:overview} sketches.

The profiling behind each proposal is selective: the agents profile at the level where they look for a gain.
To find overhead outside the CUDA graphs, they profile a request's whole path through serving, splitting its time into stages such as queueing, scheduling, prefill, cache transfer and decode steps.
To find where a serving step's time goes, they profile across the kernels of its CUDA graph.
Each kernel's time shows which kernels are most worth optimizing further, and the sequence of kernels shows which ones could be fused into others.
To speed up such a kernel, they profile inside it.
SM-clock stamps and CUPTI's samples of DRAM and compute utilization~\cite{cupti} give a timeline of what each warp does and how busy the GPU is.
For this loop to work, the agents must see where the time goes and be able to change any part of serving; \S\ref{sec:harness-program} and \S\ref{sec:harness-serving} show how \sys gives them both.

\subsection{Explicit Graphs of Kernels from Source}
\label{sec:harness-program}

The graph IR is the agents' search space.
A program in it states, before anything runs, which kernels a serving step launches and when each may start, and every kernel in it can be changed down to its source.
Two tools support the agents' changes: a verifier checks every program, and a memory planner allocates its temporary values.

\paragraph{Static, explicit graphs.}
The agents write each GPU's share of a prefill or decode step, drafter included, as a static program, so different GPUs can take different roles.
A program is a graph whose nodes call kernels on tensor values and whose edges order them.
\sys derives the edges that the data requires from each kernel call's declared reads and writes, so the agents never track hazards by hand.
Each edge also has a type, which says when the consumer may start: a \emph{completion edge} starts it after the producer finishes, and a \emph{programmatic edge} while the producer still runs, through PDL (\S\ref{sec:bg-cuda}).
Communication is a node like any other, whose kernel carries its own cross-GPU protocol.
The optimizations of \S\ref{sec:intro} thus become edits to the graph: fusing kernels merges nodes, and writing communication into a compute kernel replaces both nodes with one new kernel that computes and communicates.
Overlap takes two forms: kernels with no path between them run concurrently, as on separate streams, and a programmatic edge lets a kernel start while its producer still runs.
After every edit, \sys derives the edges and the memory plan again, and the verifier checks every kernel call's shapes, types and memory accesses, and every edge.
The memory planner places temporary values in one arena and reuses a slot only when existing completion edges prove that every user of its old value has finished, so it never adds an edge or slows the engine.
Beyond these checks, \sys never transforms a program on its own: what the agents write is what runs.

\paragraph{Kernels from source.}
A closed library such as cuBLAS offers fixed kernels that an agent can only call.
With a kernel's source, the agent can tune it for the model's shapes, fuse it with its neighbors, and profile inside it.
The agents therefore write kernels in CUDA C++ with inline PTX, in CuTe DSL~\cite{cutlass}, or in CAKE~\cite{ye2026cake}, a kernel language for agents; each kernel compiles into a cubin and a host library.
To profile inside a kernel, the agents make it write a timestamp to global memory after each phase of a warp's work, and overlay these stamps on hardware counters sampled by Nsight Compute or CUPTI~\cite{nsightcompute,cupti}.
The resulting timeline shows what each warp does and how busy the compute units and HBM are, which guides optimizations inside a kernel, such as overlapping its phases.
Stamps from every thread block also give a CTA map of what a serving step waits for (Appendix~\ref{app:ctamap}).

\subsection{Runtime}
\label{sec:harness-serving}

The runtime turns the agents' programs into an engine.
For everything else an engine does, such as scheduling requests, managing attention caches and routing requests between prefill and decode servers, the runtime defines an interface with a default implementation, which a campaign may replace.

\paragraph{Building and replaying CUDA graphs.}
The runtime builds a CUDA graph from each program directly through the CUDA runtime API: every kernel call becomes a graph node, and every edge a dependency of the same type.
Capturing the graph from a stream instead would join consecutive kernels with implicit completion edges.
Each graph thus holds a whole serving step, drafter included, with no host synchronization.
Programs, and thus graphs, exist for each number of decoding requests ($B$) and of prefill tokens ($C$); all share the weights, attention caches and one memory arena.
Before serving, the runtime maps the buffers that kernels write across GPUs into every peer's address space, through CUDA IPC within a tray and fabric memory handles across trays.
During serving, a leader process repeatedly admits new requests, matching the prefix cache and allocating pages, selects the next batch, and replays the graph of that size on every GPU.
No host work separates two replays, because each graph sets its own next inputs and writes the new tokens into pinned host memory.
The leader blocks only when more than two serving steps are in flight; it then waits for the oldest, streams its tokens and releases the finished requests.
\label{sec:harness-measure}
The runtime also times every node and attributes each step's time to the nodes on its critical path, pointing the agents to the next direction.

\paragraph{Aggregated and disaggregated serving.}
In agentic workloads, most of the prompt is cached from earlier turns (\S\ref{sec:bg-agentx}).
The default router therefore sends every turn of a conversation to one decode server, its \emph{home}, which prefills the uncached part itself if it is shorter than a threshold.
Otherwise, a prefill server imports the cached blocks and prefills the rest, and the home server imports the new blocks.
Each server keeps its cache pages in peer-mapped memory and imports blocks with one copy kernel on its replay stream, which orders the copy before later steps without host synchronization.
The agents choose the threshold per deployment, from infinity (aggregated serving) to zero (full disaggregation).

\section{Discovered Optimizations}
\label{sec:found}

This section examines the optimizations \sys discovered: what the agents do and why their engines are fast.
\S\ref{sec:found-all} looks at all six models, \S\ref{sec:case} at \dsv in depth, and \S\ref{sec:port} at why \sys builds standalone engines rather than modifying general-purpose ones.

\subsection{Optimization Categories}
\label{sec:found-all}

\begin{figure}[t]
  \centering
  \includegraphics[width=\columnwidth]{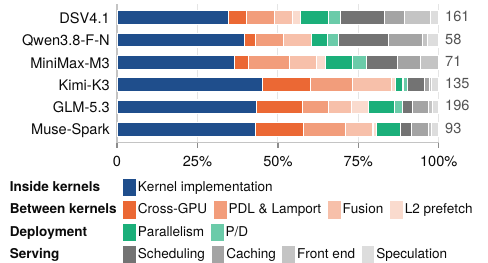}
  \vspace{-15pt}
  \caption{Optimization categories. Each bar splits one model's optimizations on Blackwell GPUs into classes (colors) and their subclasses (shades of each color); the number after it counts them.}
  \label{fig:found}
  \vspace{-5pt}%
\end{figure}

The optimizations fall into four classes (Figure~\ref{fig:found}).
(1) \emph{Optimizations inside kernels} make a single kernel faster, for example with a new algorithm or better use of tensor cores and on-chip memory.
(2) \emph{Optimizations between kernels} cut the cost of the boundaries between kernels.
On one GPU, they fuse neighboring kernels, start a kernel early with PDL, let a kernel poll its producer's data with Lamport-style synchronization, or prefetch a later kernel's data into the L2 cache.
Across GPUs, they fuse communication into computation: a kernel writes its partial results into other GPUs' buffers, where consumers poll for them.
(3) \emph{Deployment optimizations} change the parallelism and split prefill from decode, and (4) \emph{serving optimizations} change scheduling, caching, the front end and speculative decoding.
Among these classes, most of the agents' work went into kernels and the boundaries between them.
Of the \foundVersions optimizations they found on Blackwell GPUs, these two classes make up \foundStepMin\% to \foundStepMax\% of each model's.
A general-purpose engine, built from shared operators, rarely specializes to this level for one model.
Appendix~\ref{app:found} describes more.

\subsection{Case Study: \texorpdfstring{\dsv}{DeepSeek-V4.1-Flash}}
\label{sec:case}

The agents ran two campaigns for \dsv on GB300, and this subsection describes four of their optimizations.
(1) The first campaign targeted ultra-low latency, making decoding for a single user as fast as possible.
With one user, a decode step is bound by HBM bandwidth, and HBM sits idle while one kernel finishes and the next starts.
Three optimizations shortened the step, mostly at these boundaries: fine-grained synchronization, fusion and a better data-movement path.
(2) The second campaign extended the whole frontier of throughput per GPU against interactivity.
There the fourth optimization gave the largest gain: searching deployment configurations by predicting their performance before running them.
Together the campaigns took \caseDsvDays days and about \caseDsvGpuHours GPU-hours, counting every direction the agents tried (Appendix~\ref{app:cost}).

\label{sec:case-c1}%

\begin{figure}[!t]
  \centering
  \includegraphics[width=\columnwidth]{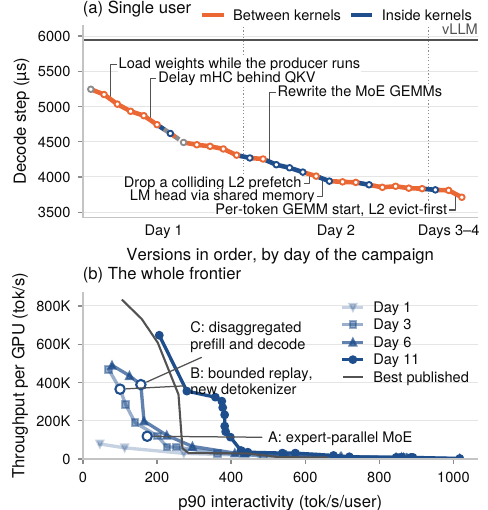}
  \caption{\dsv's two campaigns on GB300. (a) Decode-step time of each version in the ultra-low-latency, single-user campaign, on four decode GPUs. A segment's color shows where its version saved time; gray dotted segments only changed the measurement. (b) \sys's frontier at the end of each labeled day, with its own prefill; circles mark the first configurations with the labeled changes. Gray: the best published results.}
  \label{fig:case}
\end{figure}

\paragraph{Fine-grained synchronization.}
Fine-grained synchronization saves \dsvSyncSavePct of the final engine's decode-step time.
With it, each kernel waits only for the data it needs, not for its producer to finish, so it loads its weights while its producer runs.
The agents built fine-grained synchronization from the graph IR's programmatic edges.
Across GPUs, a kernel polls the data other GPUs write, instead of all GPUs synchronizing in a separate all-reduce kernel.
For example, in each MoE layer's routed experts, a first GEMM computes the gate and up projections, and a second GEMM computes the down projection from its output.
The second GEMM need not wait for the whole first GEMM: it starts on a tile of tokens as soon as a per-tile counter shows that the first GEMM has stored the tile's output, which saved \caseAdmissionSave\us.
On the other hand, starting a kernel early can also hurt, because kernels that run at the same time compete for SMs: delaying a small hyper-connection (mHC) kernel until the QKV projection finished saved \caseOrderSave\us.

\begin{figure}[t]
  \centering
  \includegraphics[width=\columnwidth]{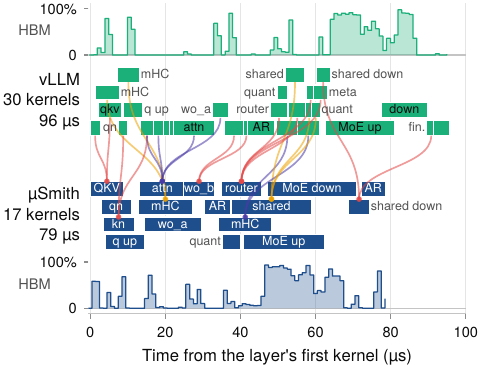}%
  \vspace{-5pt}  %
  \caption{One \dsv layer serving a single user, vLLM (top) against \sys (bottom). Bars are kernels; curves join each fused kernel to the vLLM kernels it replaces; strips plot HBM utilization. \sys runs \fusionOursKernels kernels instead of \fusionBaseKernels and keeps HBM at \fusionOursDram\% mean utilization instead of \fusionBaseDram\%.}
  \label{fig:fusion}
\end{figure}

\paragraph{Fusion across operator boundaries.}
Fusion removes the boundaries between neighboring kernels.
Fusions in the attention, the MoE router, both halves of the shared expert, the mHC coefficients, the QKV projection and the all-reduces, together with two dropped glue kernels, leave each layer with \fusionFewer fewer kernels than vLLM's (Figure~\ref{fig:fusion}).

\paragraph{Optimizing the data-movement path.}
The remaining changes optimized how weights stream from HBM through the L2 cache into each SM.
First, the QKV projection prefetched its weights into L2 while the GPUs exchanged each layer's results; removing the prefetch saved \casePrefetchSave\us.
Second, the LM head read its weights through L1 with small loads, so it streamed them \caseHeadSlowdown times slower when a small kernel on the same SM shrank its shared memory.
Copying them in bulk into shared memory saved \caseHeadSave\us.
Over the ultra-low-latency campaign, the agents' optimizations shortened the decode step by \caseDsvStepPct\%; those between kernels saved over twice as much as those inside kernels (Figure~\ref{fig:case}a).

\paragraph{Searching deployments by predicting performance.}
\label{sec:case-frontier}
In the second campaign, the largest gain came from choosing the deployment configuration.
Instead of running and profiling every configuration, the agents first predicted its performance from earlier measurements, and ran only the configurations predicted to beat the current frontier (Figure~\ref{fig:case}b).
When a run missed its prediction, they found out why and fixed the prediction.
On 24 GPUs, a configuration they found reaches a p90 interactivity of \caseSameOursP tokens per second per user, against \caseSameBaseP for Dynamo's published 24-GPU deployment, with higher throughput per GPU.

\subsection{Standalone Engines vs.\ General-Purpose Engines}
\label{sec:port}

\sys builds a standalone engine for each model instead of modifying a general-purpose engine such as vLLM or SGLang, because many of the agents' optimizations would require rewriting the engine's core.
First, \sys runs each prefill or decode step in one GPU graph with no host synchronization, including drafting and verification.
General-purpose engines, in contrast, prepare each step's inputs, such as the attention metadata, on the host, so a port would add host work to every step.
Second, \sys's kernels synchronize directly: a kernel polls for the data that its producer, on the same GPU or another, writes into \sys's buffers.
A general-purpose engine cannot adopt such a kernel without also adopting its producers and their buffers.
Third, \sys's kernels are free to choose their own memory layouts.
For a single user, its attention indexes the KV cache by token position, so a port would have to rewrite it for a paged KV cache.
Its fused MoE kernels read expert weights in their own row order, so a port would need a second copy of the experts or new kernels.

\section{Evaluation}
\label{sec:frontier}

In this section, ``\sys{}'' refers to the specialized serving engines built with \sys.
We evaluate \sys on six models against the best published results.
All engines were built by Claude Code~\cite{anthropic_claudecode} with Opus 5.5~\cite{anthropic_opus55}; \S\ref{sec:method} describes the rest of the setup.
The rest of the section shows that \sys
beats the best published results across the frontier (\S\ref{sec:eval-frontier}),
serves a single user faster than them (\S\ref{sec:eval-c1}),
carries over to older GPUs (\S\ref{sec:eval-hardware}), and
preserves the model's accuracy (\S\ref{sec:eval-accuracy}).
The appendix adds the baselines' configurations (Appendix~\ref{app:baselines}), the Pareto fronts split by deployment (Appendix~\ref{app:deploy}), time to first token and end-to-end latency (Appendix~\ref{app:latency}), and each configuration's GSM8K score (Appendix~\ref{app:accuracy}).

\begin{figure*}[t]
  \centering
  \includegraphics[width=\textwidth]{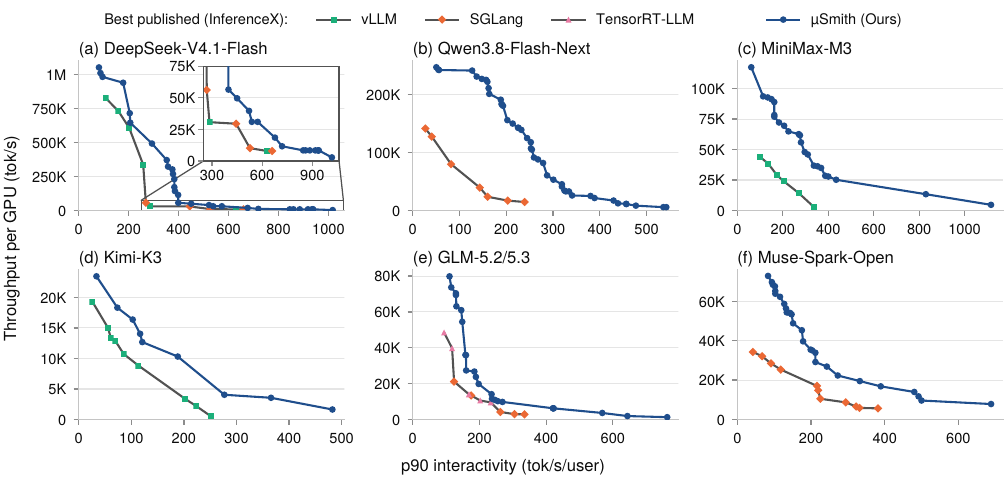}%
  \vspace{-2pt}  %
  \caption{Throughput per GPU against p90 interactivity on AgentX, GB300; up and to the right is better. Blue: the Pareto front of \sys's runs. Gray: the Pareto front of every InferenceX record of the model, from any engine and deployment (for GLM-5.3, of GLM-5.2's records). Throughput counts every GPU of a deployment, prefill GPUs included. The inset in (a) magnifies the boxed region.}
  \label{fig:frontier}
  \vspace{-2pt}
\end{figure*}
\subsection{Methodology}
\label{sec:method}

\begin{table}[t]
  \caption{The six models. Params: total and active per token. Attention: decoder layers of each kind; linear is Gated DeltaNet or Kimi Delta Attention, sliding is sliding-window attention. MoE Experts: routed experts per token, out of all.
    }
  \label{tab:models}
  \centering
  \footnotesize
  \setlength{\tabcolsep}{2.5pt}
  \begin{tabular}{@{}lrlr@{}}
    \toprule
    Model & Params & Attention & Experts \\
    \midrule
    \dsv & 552B/16B & 38 sparse, 2 sliding & 6/384 \\
    Qwen3.8-Flash-Next & 125B/6B & 36 linear, 12 sparse & 10/512 \\
    MiniMax-M3 & 428B/23B & 57 sparse, 3 full & 4/128 \\
    \kimi & 2.8T/104B & 69 linear, 24 full & 16/896 \\
    \glm & 744B/40B & 78 sparse & 8/256 \\
    Muse-Spark-Open & 816B/42B & 46 sliding, 16 full & 8/256 \\
    \bottomrule
  \end{tabular}
\end{table}

\paragraph{Large language models.}
We evaluate \sys on six open-weight mixture-of-experts LLMs, from 125B to 2.8T parameters (Table~\ref{tab:models}).
They are \dsv~\cite{deepseek2026v4,deepseek2026v41flash}, Qwen3.8-Flash-Next~\cite{qwen2026next}, MiniMax-M3~\cite{minimax2026m3}, \kimi~\cite{kimi2026k3}, \glm~\cite{glm2026glm5} and Muse-Spark-Open~\cite{meta2026musesparkopen}.
Their layers mix four kinds of attention: full; sliding-window~\cite{beltagy2020longformer,jiang2023mistral}; sparse~\cite{deepseek2025v32,deepseek2026v4}, over the tokens a learned indexer selects; and linear, here Gated DeltaNet~\cite{yang2025gdn} or Kimi Delta Attention~\cite{kimi2025linear}, which keeps a fixed-size state instead of a KV cache.
\sys runs each model from its FP4 checkpoint, as does every InferenceX record we compare with.

\paragraph{Hardware and workload.}
\sys runs every model on NVIDIA GB300 GPUs, each with 288\,GB of HBM3e, in NVL72 racks whose 72 GPUs share one NVLink domain at 1.8\,TB/s per GPU in both directions.
Its deployments use \frontGPUsMin to \frontGPUsMax GPUs of a rack.
To check that the approach also works on older GPUs, we run \dsv on one server of eight NVIDIA H100 GPUs and one of eight NVIDIA A100 GPUs (\S\ref{sec:eval-hardware}).
Each run replays sessions for one hour at a fixed concurrency $N$~\cite{agentx_method}: $N$ sessions are live at once, a new one replaces each that ends, and each keeps its recorded pauses between turns, so concurrency counts users, not requests in flight.

\paragraph{Baselines.}
The baseline for a model is every AgentX record published on InferenceX for GB300 that was run on or before 2026-10-16, from any engine (vLLM, SGLang or TensorRT-LLM, with or without Dynamo, NVIDIA's distributed serving layer) and any deployment, \frontRecords records in all.
Two models need an exception.
InferenceX has no GB300 record of \glm, so it is compared with the records of GLM-5.2, which has the same architecture and which InferenceX lists together with it.
Muse-Spark-Open had no GB300 record by that date, so it is compared with its first records, run on 2026-10-19.

\subsection{The Whole Frontier}
\label{sec:eval-frontier}

On every model, \sys's Pareto front lies above the best published results across the whole frontier (Figure~\ref{fig:frontier}): at every interactivity the published front reaches, \sys delivers more throughput per GPU.
To compare the fronts, we take each point of \sys's front whose interactivity the published front also reaches, and divide its throughput per GPU by the published front's at that interactivity, interpolated between the published points.
At equal interactivity, \sys delivers \qwenFrontX\x the best published throughput per GPU on Qwen3.8-Flash-Next, \minimaxFrontX\x on MiniMax-M3, \dsvFrontX\x on \dsv, \kimiFrontX\x on \kimi, \museFrontX\x on Muse-Spark-Open and \glmFrontX\x on \glm against GLM-5.2's records.

The gains have two sources: the deployment each campaign chooses for its model (\S\ref{sec:agents}), and the speed of the engine.
The best deployment differs by model (\S\ref{sec:intro}).
Every published record of MiniMax-M3 is disaggregated, but all of \sys's front is aggregated; every published record of Qwen3.8-Flash-Next is aggregated, but most of \sys's front is disaggregated.
It even changes along one front: \sys's front for \dsv is mostly aggregated up to \dsvAggFrontTopConc users and disaggregated beyond.
The engine's own speed shows when both sides use the same kind of deployment.
Comparing aggregated deployments alone, \sys still delivers \dsvAggFrontX\x the published throughput per GPU on \dsv and \qwenAggFrontX\x on Qwen3.8-Flash-Next.
Appendix~\ref{app:deploy} plots aggregated and disaggregated fronts separately.

\subsection{Single-User Serving}
\label{sec:eval-c1}

With a single user (concurrency one in the benchmark), \sys serves \allOneX\x faster than the most interactive published record with the same GPU count and deployment (Figure~\ref{fig:c1}, in the introduction).
The largest gain is on \glm (\glmOneX\x, against GLM-5.2's record); \sys is \minimaxOneX\x faster on MiniMax-M3, \kimiOneX\x on \kimi, \qwenOneX\x on Qwen3.8-Flash-Next and \dsvOneX\x on \dsv.
On MiniMax-M3, InferenceX's only single-user record is a \minimaxOneEngine deployment that prefills on four GPUs and decodes on four, so we compare it with \sys's most interactive run deployed the same way.
On Muse-Spark-Open, which Figure~\ref{fig:c1} does not show, \sys is \museOneX\x faster than \museOneEngine.
\S\ref{sec:case} shows where this speed comes from on \dsv: HBM bandwidth bounds a single user's decode step, and kernel fusion and overlap keep HBM busy.

\begin{figure}[t]
  \centering
  \includegraphics[width=\columnwidth]{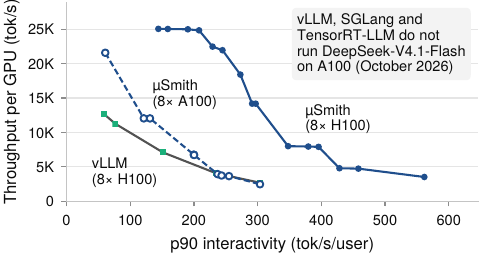}%
  \vspace{-2pt}  %
  \caption{\dsv on eight H100 and eight A100 GPUs: \sys's Pareto fronts against the best published results on H100, as in Figure~\ref{fig:frontier}. InferenceX has no A100 record.}
  \label{fig:hardware}
  \vspace{-2pt}
\end{figure}

\subsection{Across GPU Generations}
\label{sec:eval-hardware}

\sys's approach works across GPU generations: moving an engine to another GPU takes one more campaign, not a wait for the general-purpose engines to support it.
On a newer GPU, the agents adopt its new features; on an older one, they remove the engine's dependence on features it lacks.
H100, for example, lacks FP4 tensor cores, so \dsv's FP4 experts are dequantized inside the kernel that multiplies them.
The engine serves a single user \hOneX\x faster than the most interactive published H100 record, and its front delivers \hFrontX\x the published throughput per GPU at equal interactivity (Figure~\ref{fig:hardware}).

For older GPUs that general-purpose engines do not support, the agents built an engine within \aBuildWithin and completed its front in \aFrontWithin.
No general-purpose engine serves \dsv on A100: TensorRT-LLM supports it only on Hopper and Blackwell~\cite{trtllm_v140rc1}, and vLLM and SGLang fail on kernels with no Ampere form.
The H100 and A100 campaigns started together, from one port of the GB300 engine to both GPUs.
On A100, the agents rewrote the kernels that rely on features it lacks, such as FP8 matrix instructions.
Each FP8 matrix multiply, for example, runs as two FP16 ones with the same result.
Within \aBuildWithin, the engine had served full-length AgentX runs at concurrencies 1, 4, 8 and 16.
With no A100 baseline, we compare this A100 engine with the best published results on H100, a newer GPU.
Even one GPU generation behind, it matches or beats them.
The A100 engine serves a single user as fast as the most interactive H100 record.
At equal interactivity, its A100 front delivers \aOverHX\x the throughput per GPU of the published H100 front.

\subsection{Accuracy}
\label{sec:eval-accuracy}

The AgentX benchmark~\cite{agentx_method} requires accuracy evaluation on the GSM8K~\cite{cobbe2021gsm8k} dataset (with lm-eval, 5-shot, greedy decoding and strict match), with speculative decoding verifying its drafts for real rather than at the simulated acceptance of the performance runs (Appendix~\ref{app:acceptance}).
The scores of \sys come from \accRuns runs on every configuration of its Pareto fronts, and Appendix~\ref{app:accuracy} plots each one.
Every \sys score is at least \accMinOurs\%, and on no model is \sys's mean score more than \accMeanBelow points below that of AgentX's reference.
This gap is smaller than the spread of the scores of published results, which span up to \accBaseSpan points for one model.
GSM8K can still miss a change's numerical impact (\S\ref{sec:discussion}), so \sys also adds numerical gates (microbenchmarks) that measure that impact component by component.

\section{Related Work}
\label{sec:related}

\paragraph{Agents for systems and kernels.}
VibeServe~\cite{kamahori2026vibeserve} has agents assemble a serving system for each scenario from existing libraries and engines on one node, MetaInfer~\cite{chen2026metainfer} generates a compact engine for each accelerator, InferenceBench~\cite{yeon2026inferencebench} has agents build a server on one GPU, and agents also patch general-purpose engines~\cite{williams2026sweserve} and inference scripts~\cite{zeng2026llm4llm}.
\sys instead targets standard serving of frontier models on many GPUs, and its agents write almost every decode kernel and cross-GPU protocol from source.
Agents also tune single-GPU kernels, scored by benchmarks~\cite{ouyang2025kernelbench,xing2026flashinferbench,lin2026solexecbench} and improved by reinforcement learning~\cite{baronio2025kevin,li2026cudal1,dai2026cudaagent} and agentic search~\cite{zhang2026accelopt,ye2026cake,shui2026harness}. 
Evolutionary search finds algorithms against a simulator~\cite{novikov2025alphaevolve,cheng2025barbarians,hamadanian2025glia}, and auto-schedulers search fixed schedule spaces~\cite{chen2018tvm,zheng2020ansor,adams2019halide}; \sys's agents control the whole engine, from kernels to deployment.

\paragraph{General-purpose engines.}
vLLM~\cite{kwon2023vllm}, SGLang~\cite{zheng2024sglang} and TensorRT-LLM~\cite{trtllm} serve many models from one code base, with shared schedulers, caches and kernel libraries~\cite{ye2025flashinfer}, replay decode steps as CUDA graphs~\cite{nvidia_cudagraphs,kwon2020nimble,ghosh2025pygraph}, and increasingly launch kernels early with PDL~\cite{nvidia_pdl}, wired by hand, so a change for one model must not slow down or break another.
\sys instead has agents build a separate engine for each model and hardware, whose graph shows every kernel and edge, and whose deployment, from disaggregation~\cite{zhong2024distserve,patel2024splitwise,qin2025mooncake} to speculative decoding~\cite{li2025eagle3,chen2026dflash,liu2026specillusion}, the agents choose per frontier point.

\paragraph{Cutting the cost of kernel boundaries.}
Analytical models relate decode latency to bandwidth and synchronization~\cite{pope2023efficiently,davies2025liminal}, and even with CUDA graphs, engines use about half the memory bandwidth for one user on small dense models~\cite{spector2025nobubbles}.
Persistent megakernels~\cite{spector2025nobubbles,cheng2026mpk,jin2026eventtensor} and tile-level runtimes such as TileRT, which targets single-user latency on a few models~\cite{tilert2025}, remove kernel boundaries, and agents have synthesized megakernels for models of up to 13B parameters~\cite{jaber2026automegakernel,li2026forgemegakernel}.
But a megakernel's stages share one budget of registers, shared memory and instruction cache: fusing \glm's attention and MoE into one kernel made its decode step \glmFusedSlowerUs\us slower (Appendix~\ref{app:found}), so \sys does not fold a whole forward pass into one kernel, and its agents fuse kernels only where measurement shows a gain.
Communication libraries overlap transfers with computation for throughput-oriented tensor and expert parallelism~\cite{chang2024flux,zheng2025tilelink,zhang2025comet,pati2024t3,gond2026tokenweave,zheng2025tritondistributed,sul2026parallelkittens} or shorten small all-reduces~\cite{korzh2024multishot,vllm_customallreduce,taneja2026sifar,shen2026microsecond}; \sys's engines instead fuse communication into computation: a kernel writes its partial sums into other GPUs' buffers, where consumers poll for them.

\section{Discussion}
\label{sec:discussion}

\paragraph{Resources and cost.}
\sys needs an agent backed by a model with strong coding and tool-calling capabilities, and it consumes a substantial number of tokens.
In addition, \sys needs access to GPU-powered machines to test and measure the performance of its generated serving engines during the agentic loop.
All of our experiments relied on Claude Code~\cite{anthropic_claudecode} with Claude Opus 5.5~\cite{anthropic_opus55} (\S\ref{sec:frontier}).
\S\ref{sec:case} gives the days and GPU-hours of \dsv's two campaigns.
We are exploring how well \sys works with weaker agents and models, and how to cut its token and GPU-hour use without degrading its engines or taking longer to build them.

\paragraph{Benchmark reliability.}
We observe that when the benchmark itself is ill-defined or lacks proper constraints, the agent can implement counterproductive optimizations that cannot be used reliably in practice.
We observe two examples in AgentX.
First, accuracy evaluation only on the GSM8K dataset is a loose requirement.
We find that many optimization techniques, such as a 4-bit KV cache~\cite{lin2025qserve} and 4-bit indexer keys in sparse attention~\cite{deepseek2025v32,deepseek2026v4}, have significant numerical impacts.
Yet these impacts do not show up as lower accuracy on GSM8K.
\sys therefore adds numerical gates that ask the agent to build microbenchmarks that validate the numerical impact of individual components.
Second, p90 interactivity, the primary x-axis of AgentX, reflects decode latency but not  prefill latency.
We observe that agents told to optimize p90 interactivity alone often explore techniques that blow up TTFT,
such as offloading KV caches to host memory and reloading them in bulk.
\sys therefore adds TTFT gates.
While the agent optimizes decode latency, it must keep TTFT from regressing, so end-to-end latency improves as well.
Based on these lessons from AgentX, we draw two best practices for applying \sys to production use cases: (i) the benchmark and the accuracy-evaluation dataset should be curated from live traffic, and (ii) the objectives and gates should follow the use cases' requirements.

\section{Conclusion}
\label{sec:conclusion}

General-purpose serving engines cannot be the fastest for every model, hardware and traffic load.
Their abstraction layers fix how kernels are implemented, fused and overlapped.
\sys instead enables coding agents to build a serving engine specialized for each model and hardware, and then to optimize it in an agentic loop.
Each serving step is an explicit graph of kernels compiled from source, so the agents can change any part of serving.
On six models on NVIDIA GB300, the agent-built engines outperform the best published vLLM, SGLang and TensorRT-LLM results along the whole Pareto frontier.
These results herald an agentic future where specialized serving engines are ``made-to-order'' with astonishing performance compared to today's general-purpose engines.

\bibliography{references}
\bibliographystyle{mlsys2025}

\section*{AI Usage Disclosure}

Generative AI is both the subject of this work and a tool we used to produce it.
We describe each use below.

\paragraph{The system and its experiments.}
In \sys, coding agents build the serving engines (\S\ref{sec:agents}).
Our campaigns ran Claude Code~\cite{anthropic_claudecode} with Claude Opus 5.5~\cite{anthropic_opus55}.
In each campaign, a person wrote the goal: the model, the hardware, the benchmark, the baseline and the correctness gates.
The agents then wrote the engine's kernels, programs and drafter, profiled them, and ran the benchmarks and the accuracy gates.
These engines and their measurements are the paper's experimental results.

\paragraph{Code.}
We designed \sys's graph IR and runtime together with agents, and the agents implemented them under our review, mainly with Claude Code and Claude Opus 5.5.
They also wrote the scripts that collect the results, compute the numbers in the text and draw the figures.

\paragraph{Experiment design and data.}
We chose the benchmark, the baselines and the metrics, often among options that agents proposed.
Agents ran the experiments.
Scripts that they wrote take every reported number from the archived run records or from InferenceX's published records.
No model generated any result: each number was measured on GPUs or comes from a published record.

\paragraph{Literature search.}
We did most of the literature search, and agents helped us find and summarize related work.

\paragraph{Writing and figures.}
Agents drafted most of the text and revised it at our request.
We decided the paper's structure, its claims and the design of each figure, and we recorded every decision in a log that the agents follow.
Agents drew the figures with plotting scripts and checked the prose against a writing guide that we chose.
We then reviewed and revised the paper end-to-end.

\section*{Appendix}
\appendix

\appendix

\makeatletter
\setlength{\@fptop}{0pt}\setlength{\@fpsep}{10pt plus 2pt}\setlength{\@fpbot}{0pt plus 1fil}
\setlength{\@dblfptop}{0pt}\setlength{\@dblfpsep}{10pt plus 2pt}\setlength{\@dblfpbot}{0pt plus 1fil}
\makeatother
\renewcommand{\topfraction}{0.95}\renewcommand{\bottomfraction}{0.9}\renewcommand{\textfraction}{0.05}
\renewcommand{\floatpagefraction}{0.8}\renewcommand{\dbltopfraction}{0.95}\renewcommand{\dblfloatpagefraction}{0.8}
\setcounter{topnumber}{4}\setcounter{bottomnumber}{3}\setcounter{totalnumber}{8}\setcounter{dbltopnumber}{3}

\section{Baseline configurations}
\label{app:baselines}

\paragraph{Common protocol.}
Every AgentX run uses the InferenceX agentic trace-replay client (InferenceX commit 7ffba3c, AIPerf 89b21867) at concurrency one for 3,600\,s over the 393-session corpus. Interactivity is $1/\mathrm{ITL}$ at the stated percentile, in \tps.
General-purpose engines run unmodified from public images or wheels, with pinned checkpoints (\dsv 2cba9e42, \glm aca966e4, \kimi f831ab66).
Unless noted, a general-purpose engine serves prefill and decode on the same GPUs.
For \glm, \sys decodes on its own GPUs behind a stock vLLM prefill server on separate GPUs (16 decode + 8 prefill), and for \dsv, Figure~\ref{fig:c1} compares \sys's aggregated engine on four GPUs with the published aggregated record; \kimi's rows prefill on their own GPUs.
To choose a shape we ran a short TPOT probe: three completions with seeded random prompts of 2K, 32K and 32K tokens (the second 32K one a prefix-cache hit), 256 greedy output tokens each, timed as decode wall time per token at the client.
The fastest shape got the one-hour AgentX run.
Tables~\ref{tab:app-baselines} and~\ref{tab:app-probes} list the baseline runs and every \glm and \kimi probe.

\begin{table*}[t]
  \caption{Baseline runs (AgentX, concurrency one, 3,600\,s), with \sys for reference. vLLM 75e3b17c0 is 0.31.1rc1.dev211. Coloc.: prefill shares the decode GPUs. Req.: profiled requests (errors). Shape: decode GPUs in parentheses. TPOT: AgentX ITL p50 / p90 in ms. p90: interactivity in \tps. $^a$249.5 without 55 records that stream faster than the drafter can generate. $^b$The InferenceX zero-error check fails. $^c$Median of 24 requests of about 10K input tokens.}
  \label{tab:app-baselines}
  \centering
  \footnotesize
  \setlength{\tabcolsep}{3pt}
  \begin{tabular}{@{}l l >{\raggedright\arraybackslash}p{152pt} l r r r@{}}
    \toprule
    System & Shape & Speculation; acceptance & Prefill & Req. & TPOT & p90 \\
    \midrule
    \multicolumn{7}{@{}l}{\emph{\dsv, GB300}} \\
    vLLM 75e3b17c0 & TP4 (4) & DSpark, 5 drafts; synthetic, AL 3.51 & coloc. & 324 (0) & 1.51 / 1.57 & 635.0 \\
    same, 1P1D over NIXL & TP4 (4) & same & 4 GPUs & 308 (1)$^b$ & 1.46 / 1.56 & 639.7 \\
    vLLM, record 444035 & TP4 (4) & DSpark, 5 drafts; synthetic, AL 3.51 & coloc. & 336 & -- / 1.67 & 598.8 \\
    SGLang, record 443457 & TP4 (4) & as published & coloc. & 287 & -- / 2.63 & 380.2 \\
    SGLang, record 445277 & (4) & as published & coloc. & -- & -- / 1.52 & 659.7 \\
    \sys & TP4 (4) & simulated, AL 3.51 & coloc. & 487 (1) & 1.04 / 1.07 & 938.6 \\
    \midrule
    \multicolumn{7}{@{}l}{\emph{\glm, GB300 (TileRT: MI355X)}} \\
    vLLM 75e3b17c0 & TP16 (16) & MTP, $K{=}3$; synthetic, AL 2.99 & coloc. & 250 (0) & 3.81 / 4.15 & 241.1 \\
    SGLang 0.5.21 & TP8 (8) & MTP layer as EAGLE, $K{=}3$; simulated, AL 2.99 & coloc. & 319 (5)$^b$ & 3.45 / 3.55 & 281.7 \\
    TensorRT-LLM 1.3.0rc29 & TP8 EP8 (8) & MTP, $K{=}3$; 1.99 accepted drafts forced & coloc. & 240 (0) & 4.51 / 4.86 & 205.7 \\
    TileRT, record 442998 & TP8 (8) & MTP, as published & 8 GPUs & -- & -- / 2.02 & 494.3 \\
    \sys & TP16 (16) & MTP, $K{=}3$; simulated, AL 2.99 & 8 GPUs & 315 & 1.20 / 1.21 & 823.6 \\
    \midrule
    \multicolumn{7}{@{}l}{\emph{\kimi, GB300}} \\
    vLLM 75e3b17c0 & TP16 DCP16 (16) & DSpark, 7 drafts, greedy; synthetic, AL 3.78 & coloc. & 257 (1)$^b$ & 3.39 / 3.86 & 258.9$^a$ \\
    vLLM, 1P1D & (8) & synthetic, AL 3.78 & separate & -- & -- & 229.9 \\
    SGLang 0.5.21 & TP8 (8) & DSpark (other drafter), 7 drafts; simulated, AL 3.78 & coloc. & 212 (0) & 6.61 / 7.52 & 132.9 \\
    Dynamo-vLLM, rec.\ 442102 & TP8 (8) & as published & coloc. & 249 & -- / 4.47 & 223.5 \\
    Dynamo-vLLM, rec.\ 442096 & TP8 (24) & as published & 8 GPUs & 249 & -- / 3.98 & 251.3 \\
    \sys, 8 GPUs & TP8 (8) & DSpark, 7 drafts, probabilistic; simulated, AL 3.84 & coloc. & 284 (1) & 2.62 / 2.75 & 364.2 \\
    \sys, 16 GPUs & TP16 DCP16 (16) & DSpark, 7 drafts, probabilistic; simulated, AL 3.84 & coloc. & 305 (1) & 2.01 / 2.07 & 482.5 \\
    \midrule
    \multicolumn{7}{@{}l}{\emph{\glmf, GB300}} \\
    SGLang nightly & (4) & DFlash2, block 8; real & coloc. & 24 & -- & 348.3$^c$ \\
    \sys & (4) & DFlash2, block 8; real & -- & 24 & -- & 726.9$^c$ \\
    \bottomrule
  \end{tabular}
\end{table*}

\paragraph{\dsv.}
The stock vLLM comparator (635.0\tps) runs the serving flags of InferenceX record 444035, the best published GB300 result, on vLLM commit 75e3b17c0 (0.31.1rc1.dev211), installed in the vLLM nightly image the record used (ac9126e58aa7).
The configuration is aggregated TP4 on one four-GPU tray with the V2 model runner, and its flags are:
{\sloppy
\begin{itemize}
  \item attention backend \texttt{FLASHINFER\_\allowbreak MLA\_\allowbreak SPARSE\_\allowbreak DSV41}, an FP8 KV cache, and MXFP4 indexer keys with sparse indexer logits;
  \item MoE backend \texttt{FLASHINFER\_\allowbreak TRTLLM\_\allowbreak MXFP4\_\allowbreak MXFP8} and FlashInfer autotuning;
  \item Engram tables in host memory;
  \item \texttt{VLLM\_COMPILE} with \texttt{FULL\_AND\_PIECEWISE} CUDA graphs, 4,096 batched tokens and a 1,048,576-token model length;
  \item DSpark with five drafts, probabilistic draft sampling and the synthetic rejection sampler at AL 3.51.
\end{itemize}\par}
Its tensor-parallel reductions are vLLM's fused Lamport-style one-shot all-reduce with the mHC fold and the next norm, 77 boundaries per decode step.

To check these flags we swept single-flag overrides on the same tray, measuring the decode step at a 524,288-token context.
The record's flags gave 5.36\ms.
FlashMLA sparse attention gave 5.55\ms; FlashMLA ``mega'' attention gave 6.59\ms with an NVFP4 KV cache and 6.61\ms with FP8; the DeepGEMM and FlashInfer-CUTLASS MoE backends gave 8.15 and 7.07\ms.
The CuTe-DSL MoE backend and the expert-parallel ``mega'' MoE backend refused the configuration.
The sweep did not vary graph modes or the linear-layer backend.

Disaggregating the same build (4 prefill + 4 decode GPUs, vLLM's NIXL connector, vLLM's example proxy with one transport-only change to the streaming content type) gives 639.7\tps; one 1-token turn returned no content, so InferenceX's zero-error check fails.
We ran no TensorRT-LLM baseline: its latest release at the time of our runs (1.3.0rc29) registered the V4 architecture but not V4.1.
Support for V4.1 arrived in release 1.4.0rc1 on 2026-10-22, for Hopper and Blackwell GPUs only.

\paragraph{\glm.}
\emph{vLLM} uses the same build as \dsv: TP16 over four trays, FlashMLA sparse attention, an FP8 KV cache (block 64), and MTP with three drafts and synthetic acceptance at 2.99.
CUDA graphs (\texttt{FULL\_AND\_PIECEWISE}) and the all-reduce (FlashInfer MNNVL one-shot with fused residual and norm) are vLLM's defaults.
vLLM auto-enables breakable CUDA graphs for this architecture, which forces the torch.compile mode to none.
The auto-selected FlashInfer sparse MLA backend has no decode kernel for four heads per GPU and fails at startup; FlashMLA pads the four heads to 64.
At TP16 the decode step is 11.8\ms, 96.6\% GPU-busy, with 2,722 kernels.
The idle gap within it is 0.40\ms, and the MTP drafter takes 0.86\ms.
TP8 was 6.6\% slower, and three single-knob probes (compile settings, NCCL symmetric-memory all-reduce) changed TPOT by $+0.1\%$ to $+2.8\%$; none was faster.

\emph{SGLang} 0.5.21 runs the checkpoint's MTP layer as EAGLE (3 steps, top-1, 4 draft tokens) with an FP8 KV cache.
It auto-selects the DSA attention backend (TRT-LLM kernels), the FlashInfer TRT-LLM MoE runner and FlashInfer MNNVL all-reduce fusion.
At TP16 only FlashMLA sparse attention with a BF16 KV cache starts, and TP8 is fastest.
Its AgentX run has a caveat: matched to \sys's requests, SGLang ends 145 of 311 turns early (mean 840 against 1,986 output tokens), even with \texttt{ignore\_eos}.
Its per-token metrics are therefore comparable, but its end-to-end latencies are not.

\emph{TensorRT-LLM} 1.3.0rc29 runs the PyTorch backend with batch size 8, chunked prefill, CUDA graphs with padding, an FP8 KV cache with block reuse, MTP with three layers and the MNNVL all-reduce.
TP16 cannot start (its sparse attention kernel needs a multiple of eight heads per GPU), and TP8 with expert parallelism over eight GPUs and the TRT-LLM MoE backend is fastest.
The release ignores the FP8 block scales of the indexer key projection when loading \glm; supplying the correct values leaves TPOT unchanged (4.211 against 4.208\ms).
Its long-context accuracy is not evaluated.

On eight B200 GPUs we ran no general-purpose engine; the best published \glm result is TileRT on AMD MI355X (494.3\tps, eight prefill and eight decode GPUs).

\paragraph{\kimi.}
\emph{vLLM} (the same build) uses the engine flags of the InferenceX GB300 \kimi recipe, scaled to 16 GPUs without its Dynamo and Mooncake components.
This is TP16 with decode context parallelism 16 (all-to-all), the TokenSpeed MLA attention backend, an FP8 KV cache with BF16 linear-attention state, automatic MoE backend selection with FlashInfer autotuning, the FlashInfer all-reduce, prefix caching and stream interval 10.
Speculation follows \sys's earlier setting: the same DSpark drafter checkpoint, seven drafts, greedy drafting and synthetic acceptance at 3.78 (the recipe itself uses four drafts with real acceptance).
55 of its records stream faster than seven-draft DSpark can generate; without them p90 is 249.5\tps.
The single-user comparison keeps GPU counts equal, so the eight-GPU baseline is the published aggregated Dynamo-vLLM record 442102 (223.5\tps); the vLLM 1P1D run (229.9\tps) uses 16 GPUs, and the faster record 442096 (251.3\tps, three TP8 decode instances on 24 GPUs, real acceptance at 3.97) uses 32.

\emph{SGLang} 0.5.21 follows its \kimi cookbook for GB300 (flat TP8, backends auto-resolved, MXFP4 MoE through the FlashInfer TRT-LLM runner) with seven draft tokens and an FP8 KV cache.
It does not load \sys's DSpark drafter, so it uses the five-layer DSpark drafter that its recipe names; acceptance is simulated, so the drafter affects only the drafting cost, and the two drafters are of similar size.
TP8 with decode context parallelism 8 was 3.7\% faster in the probe, below our 5\% threshold for a re-run.
TP16 with decode context parallelism 16 was 23\% slower.

\paragraph{\glmf.}
Stock SGLang (a nightly image) runs the NVFP4 model card's flags with the same DFlash2 drafter, block 8, and real acceptance.
Of the drafters tried, it was the fastest.

\begin{table}[t]
  \caption{Every stock shape probed on GB300. TPOT: smoke probe (ms per token, mean of three requests; Appendix~\ref{app:baselines}). Simulated acceptance at 2.99 (\glm) or 3.78 (\kimi) unless marked. Bold: used for the AgentX run, whose p90 (tok/s/user) is in the last column. $^a$No decode kernel for four heads per GPU. $^b$Startup assertion. $^c$Emits a constant token; not used. $^d$Real acceptance on repetitive random-prompt output (AL 3.52 and 2.75); not comparable. $^e$Indexer key scales applied. $^f$AgentX TPOT p50; not probed.}
  \label{tab:app-probes}
  \centering
  \footnotesize
  \setlength{\tabcolsep}{2pt}
  \begin{tabular}{@{}l >{\raggedright\arraybackslash}p{98pt} r r r@{}}
    \toprule
    Engine & Shape and backends & GPUs & TPOT & p90 \\
    \midrule
    \multicolumn{5}{@{}l}{\emph{\glm}} \\
    vLLM & TP16, FlashInfer sparse MLA & 16 & fails$^a$ & \\
    vLLM & \textbf{TP16, FlashMLA sparse} & 16 & \textbf{3.67} & 241.1 \\
    vLLM & TP8, FlashMLA sparse & 8 & 3.91 & \\
    vLLM & TP16, compile mode 3 (overridden) & 16 & 3.68 & \\
    vLLM & TP16, full compile, no breakable graph & 16 & 3.72 & \\
    vLLM & TP16, NCCL symm.-memory all-reduce & 16 & 3.77 & \\
    SGLang & TP16, default decode kernel & 16 & fails$^a$ & \\
    SGLang & TP16, FlashMLA KV decode & 16 & fails$^b$ & \\
    SGLang & TP16, FlashMLA sparse, BF16 KV & 16 & 3.77 & \\
    SGLang & \textbf{TP8} & 8 & \textbf{3.21} & 281.7 \\
    SGLang & TP8, fixed-token simulation$^c$ & 8 & 3.18 & \\
    SGLang & TP8 EP8 & 8 & 3.64 & \\
    SGLang & TP4 & 4 & 3.75 & \\
    SGLang & TP8, real acceptance$^d$ & 8 & 2.68 & \\
    TensorRT-LLM & TP16 EP16 & 16 & fails$^a$ & \\
    TensorRT-LLM & attention DP16, EP16 & 16 & 6.62 & \\
    TensorRT-LLM & TP8 EP8, DeepGEMM MoE & 8 & 4.62 & \\
    TensorRT-LLM & \textbf{TP8 EP8, TRT-LLM MoE} & 8 & \textbf{4.21} & 205.7 \\
    TensorRT-LLM & same, all-reduce AUTO & 8 & 4.27 & \\
    TensorRT-LLM & same$^e$ & 8 & 4.21 & \\
    TensorRT-LLM & TP8, MoE tensor-parallel & 8 & 5.70 & \\
    TensorRT-LLM & TP4 EP4 & 4 & 4.69 & \\
    TensorRT-LLM & TP8 EP8, DeepGEMM, real acc.$^d$ & 8 & 4.96 & \\
    \midrule
    \multicolumn{5}{@{}l}{\emph{\kimi}} \\
    vLLM & \textbf{TP16 DCP16, recipe flags} & 16 & \textbf{3.39}$^f$ & 258.9 \\
    vLLM & 1P1D & 8 & -- & 229.9 \\
    SGLang & \textbf{TP8} & 8 & \textbf{5.35} & 132.9 \\
    SGLang & TP8 DCP8 & 8 & 5.16 & \\
    SGLang & TP16 DCP16 & 16 & 6.61 & \\
    \bottomrule
  \end{tabular}
\end{table}

\section{Simulated acceptance}
\label{app:acceptance}

InferenceX scores speculative decoding at a fixed reference acceptance length (AL) for each model and drafter.
The result then does not depend on how well a drafter guesses, and the cycle time becomes the variable that matters.
\sys follows the same rule in every AgentX run.

\paragraph{What is fixed.}
\sys imposes how many drafts each cycle accepts, and the mean over cycles is AL$-1$.
For \dsv and \kimi, \sys reproduces stock vLLM's synthetic rejection sampler.
AL becomes per-position acceptance probabilities of minimum variance: the first $\lfloor \mathrm{AL}-1\rfloor$ drafts are always accepted, the next with the fractional part of AL$-1$ as its probability, and the rest never.
At \dsv's AL of 3.51, each cycle therefore commits three or four tokens, four with probability 0.51.
\kimi drafts with probabilistic sampling, and its AL is InferenceX's reference for that sampling, which depends on the number of drafts.
Its runs at concurrency 16 or less draft seven tokens, at AL 3.84, so a cycle commits three or four tokens, four with probability 0.84; its runs at concurrency 48 or more draft three, at AL 3.00, so every cycle commits exactly three.
Each draft's accept test uses a counter-based pseudo-random number keyed by the request's seed and the token position, from the same generator as vLLM.
\dsv evaluates the draw on the GPU inside the cycle's commit stage.
\kimi computes each request's whole sequence of counts on the host before its first cycle, and all ranks replay it.
For \glm, \sys uses a deterministic table instead of random draws.
The table holds the two counts adjacent to AL$-1$ in the minimum-variance proportions: for 2.99, two accepted drafts in 99 of every 100 cycles and one in the remaining cycle.
The table restarts with each request.

\paragraph{What still runs.}
Only the accept decision is replaced.
The real drafter generates every draft (5 per cycle for \dsv, 3 for \glm, and 7 or 3 for \kimi), and the target model verifies all of them in the same captured cycle as under real verification.
Every cycle thus pays the full drafting and verification cost.
Rejection also runs the normal path: the committed length advances by the accepted count plus one, entries beyond it are masked, and stateful layers keep the state of the last accepted position.
These are \kimi's delta-rule recurrent and convolution state and \dsv's compressor state, the same commit that real verification uses.
\glm forces a rejection by making the next draft disagree with the target's choice, so its ordinary accept loop runs.
The emitted tokens are the accepted drafts followed by the target's own token at the first rejected position.
Text produced under simulated acceptance is therefore not the model's own continuation.
For this reason every accuracy measurement (GSM8K, tool calls, needle retrieval) uses real verification.

\paragraph{Measured acceptance.}
Pooled over the headline runs, the realized AL matches the reference.
\dsv's shipped engine realized 3.510 over 142,968 cycles.
\glm's table gives 2.99 by construction; earlier runs measured a pooled 2.99.
\kimi's single-user run on 16 GPUs generated 611,132 tokens in 159,835 decode cycles, 3.82 per cycle against the reference 3.84 (the first token of each request comes from prefill); with three drafts, every cycle commits exactly three tokens by construction.
On the stock side, the short probes realized 2.95 tokens per streamed chunk on \glm (SGLang and TensorRT-LLM) and 3.76 on \kimi (SGLang).
With real acceptance, over two full AgentX runs each, whose long responses raise the average, \sys realized 2.96--3.07 on \dsv against 3.62--3.67 for stock vLLM.

\paragraph{General-purpose engines.}
{\sloppy
\begin{itemize}
  \item \emph{vLLM} uses its synthetic rejection sampler at the same AL. \sys reproduces this scheme for \dsv and \kimi; for \glm, \sys's table has the same marginal distribution.
  \item \emph{SGLang} sets \texttt{SGLANG\_\allowbreak SIMULATE\_\allowbreak ACC\_\allowbreak LEN} to the reference AL, with the method that matches the expected value and the real-draft-token mode. Each decode step commits 2 or 3 tokens for AL 2.99, drawn so that the mean matches; the tokens are the drafter's real chain plus the target's bonus token. Its fixed-token mode emits a constant token, so we did not use it.
  \item \emph{TensorRT-LLM} sets \texttt{TLLM\_\allowbreak SPEC\_\allowbreak DECODE\_\allowbreak FORCE\_\allowbreak NUM\_\allowbreak ACCEPTED\_\allowbreak TOKENS} to AL$-1$ (1.99). Each decode step accepts the integer part, plus one more draft with probability equal to the fractional part, consistently across ranks and under CUDA graphs.
\end{itemize}\par}
vLLM's \glm profile shows the three drafter passes in every decode step (0.86\ms of 11.8\ms), and SGLang's real-draft-token mode commits the drafter's actual tokens; we did not inspect TensorRT-LLM's drafting path under the override.
\glmf is the exception to simulated acceptance: both \sys and SGLang use real acceptance there (AL 3.21--3.29 and 3.20).
During that campaign, forced acceptance served only to time cycles with random weights.

\section{Aggregated and disaggregated fronts}
\label{app:deploy}

\begin{figure*}[t]
  \centering
  \includegraphics[width=\textwidth]{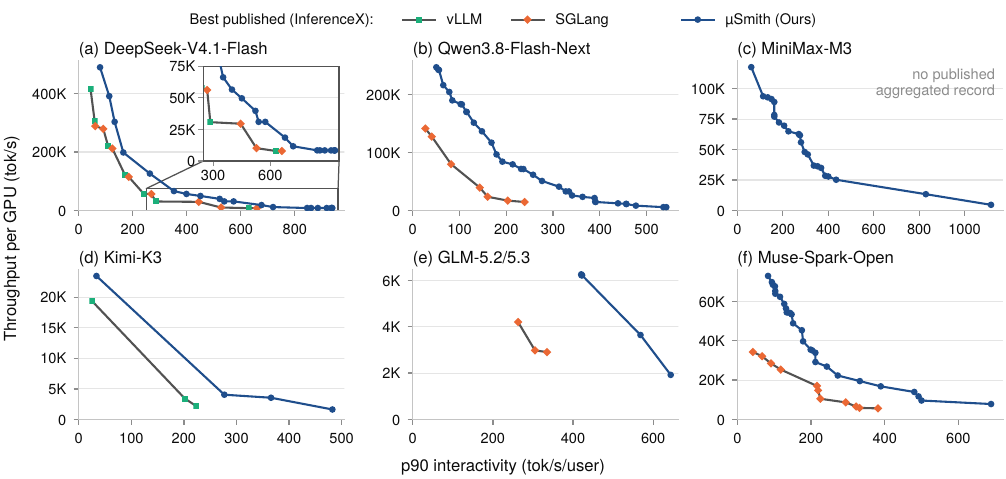}
  \caption{Throughput per GPU against p90 interactivity on AgentX, GB300, aggregated deployments only, on both sides. Fronts, marks and the inset as in Figure~\ref{fig:frontier}.}
  \label{fig:frontier-agg}
\end{figure*}

\begin{figure*}[t]
  \centering
  \includegraphics[width=\textwidth]{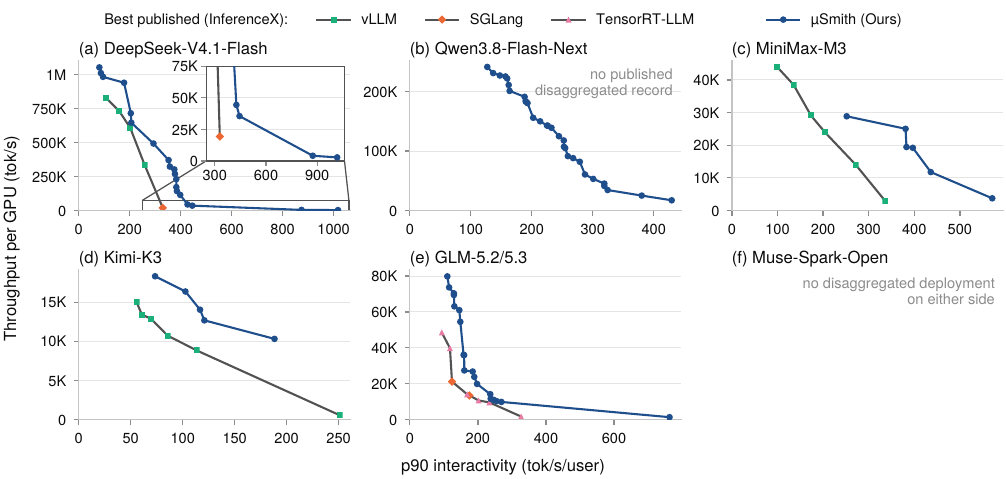}
  \caption{As Figure~\ref{fig:frontier-agg}, disaggregated deployments only, on both sides.}
  \label{fig:frontier-disagg}
\end{figure*}

Figure~\ref{fig:frontier} takes each side's front over every deployment.
An aggregated deployment runs prefill and decode on the same GPUs, and a disaggregated one runs them on separate GPUs.
Figures~\ref{fig:frontier-agg} and~\ref{fig:frontier-disagg} split the frontier by deployment: each keeps one kind, on both sides, and takes both fronts over it.

Not every model has both kinds on both sides.
InferenceX publishes only aggregated records for Qwen3.8-Flash-Next and only disaggregated ones for MiniMax-M3.
On Muse-Spark-Open, neither side has a disaggregated deployment.
Among disaggregated deployments, \sys delivers \dsvPdFrontX\x the published throughput per GPU at equal interactivity on \dsv, \minimaxPdFrontX\x on MiniMax-M3, \kimiPdFrontX\x on \kimi and \glmPdFrontX\x on \glm.
Among aggregated deployments, it delivers \dsvAggFrontX\x on \dsv, \qwenAggFrontX\x on Qwen3.8-Flash-Next, \kimiAggFrontX\x on \kimi and \museAggFrontX\x on Muse-Spark-Open.
The aggregated fronts of \glm do not overlap, because \sys's starts at a higher interactivity than the published one reaches.

\section{Time to first token and end-to-end latency}
\label{app:latency}

\begin{figure}[t]
  \centering
  \includegraphics[width=\columnwidth]{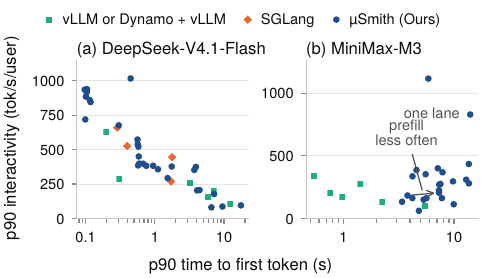}
  \caption{p90 interactivity against p90 time to first token (log scale), for the points of the Pareto fronts in Figure~\ref{fig:frontier}, on two models; up and to the left is better. Arrow: one MiniMax-M3 deployment with a prefill step at most every 50 and every 100 decode steps. One lane: a server that decodes one request at a time.}
  \label{fig:ttft}
\end{figure}

\begin{figure}[t]
  \centering
  \includegraphics[width=\columnwidth]{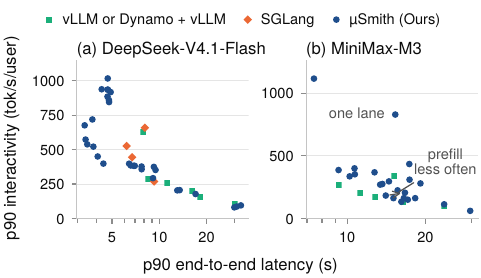}
  \caption{p90 interactivity against p90 end-to-end latency (log scale), for the points of Figure~\ref{fig:ttft}; up and to the left is better. Arrow and one lane as in Figure~\ref{fig:ttft}.}
  \label{fig:e2el}
\end{figure}

Figure~\ref{fig:frontier} scores interactivity and throughput, but a user also waits for the first token and for the last.
Figures~\ref{fig:ttft} and~\ref{fig:e2el} place the points of two models' fronts, from Figure~\ref{fig:frontier}, by their p90 interactivity and by their p90 time to first token (TTFT) or p90 end-to-end latency (E2EL).
A request's E2EL is the time from sending it to its last token.

On \dsv, \sys answers sooner, decodes faster and finishes sooner.
In both figures, every published point has a \sys point above it and to its left.
\sys's slowest first token comes at a point that carries more throughput per GPU than any published deployment: \caseDsvTtftOurs seconds at p90, against \caseDsvTtftBase seconds for the published front's slowest.

On MiniMax-M3, \sys trades some of the first token's latency for decode speed.
Its whole front is aggregated: prefill runs on the decode GPUs, and a prefill step pauses every request that is decoding.
The agents' scheduler therefore runs a prefill step at most once every $N$ decode steps, and the prompts that arrive in between share it.
On four GPUs at concurrency 44, raising $N$ from 50 to 100 raises the p90 interactivity from \caseMmEveryIntvtyFrom to \caseMmEveryIntvtyTo\tps, and the p90 TTFT from \caseMmEveryTtftFrom to \caseMmEveryTtftTo seconds.
At the extreme, a server decodes one request at a time, at \caseMmLaneIntvty\tps, while the others wait for it: its p90 TTFT is \caseMmLaneTtft seconds.
Every published point answers within \caseMmTtftBase seconds, but none decodes faster than \caseMmIntvtyBase\tps.
End to end, the faster decode makes up for the later first token: in Figure~\ref{fig:e2el}, every published point has a \sys point above it and to its left.
Raising $N$ to 100, however, also raises the p90 E2EL, from \caseMmEveryEndFrom to \caseMmEveryEndTo seconds.

\section{GSM8K accuracy}
\label{app:accuracy}

\begin{figure}[t]
  \centering
  \includegraphics[width=\columnwidth]{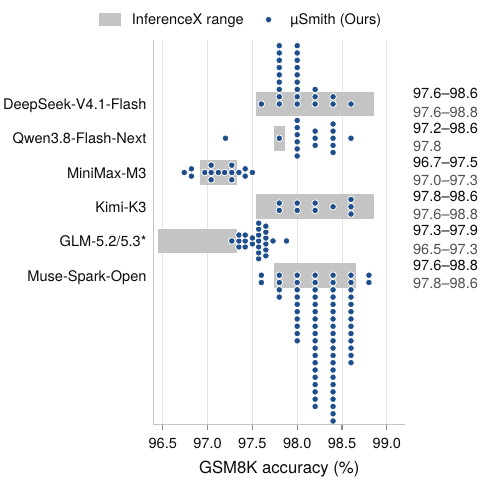}
  \caption{GSM8K accuracy on GB300, both sides scored on the same questions. Bars: the range of InferenceX's published scores; points: \sys's scores, one per measured configuration. At the right, \sys's range (top) and InferenceX's (bottom). $^*$GLM-5.3 against GLM-5.2, a different model: only its absolute scores matter, and they show \sys on track.}
  \label{fig:accuracy}
\end{figure}

Figure~\ref{fig:accuracy} shows the GSM8K scores behind the accuracy result of \S\ref{sec:eval-accuracy}, one point per measured configuration of \sys.
Where InferenceX's published evaluation covers more questions than \sys's, we rescore it on \sys's questions from its per-question log, so both sides are scored on the same questions.
On no model is \sys's lowest score more than \accMaxBelow points below InferenceX's lowest.
\glm's scores lie mostly above GLM-5.2's published range; the two are different models, so they show only that \sys's engine is on track.

\section{Campaign cost}
\label{app:cost}

Table~\ref{tab:app-gpuhours} gives the GPU time each campaign reserved.
We took it from the schedulers' accounting records: each job's elapsed time $\times$ its GPUs, matched to the campaign by job name, within the campaign's active period.
This is allocated time, not busy time, because agents hold allocations and run A/B tests inside them.
Where scheduler accounting is unavailable, we estimate from the campaign's run logs, which gives a lower bound.

\begin{table}[t]
  \caption{GPU-hours reserved by the agent campaigns, with each campaign's length in days.}
  \label{tab:app-gpuhours}
  \centering
  \footnotesize
  \setlength{\tabcolsep}{3pt}
  \begin{tabular}{@{}l l r r@{}}
    \toprule
    Campaign & GPU & Days & GPU-h \\
    \midrule
    \dsv & GB300 & 16 & 7,971 \\
    Qwen3.8-Flash-Next & GB300 & 8 & 1,891 \\
    MiniMax-M3 & GB300 & 11 & 6,739 \\
    \kimi & GB300 & 22 & 6,126$^a$ \\
    \glm & GB300 & -- & 3,570$^b$ \\
    \glmf & GB300 & 6 & -- \\
    Muse-Spark-Open & GB300 & 4 & 655 \\
    \dsv & H100 & 2 & 186 \\
    \dsv & A100 & 2 & 138 \\
    \bottomrule
  \end{tabular}
  \par\smallskip
  \raggedright
  $^a$Includes 1,362 GPU-hours estimated from the campaign's run logs; a lower bound.
  $^b$A lower bound: 2,047 GPU-hours shared with the earlier \glm campaign on B200 GPUs are not counted.
\end{table}

\section{More optimizations found by agents}
\label{app:found}

The campaigns produced both model-specific kernels and changes to shared serving code.
Table~\ref{tab:app-found} gives additional examples with their measurement scopes.
These are local comparisons; their gains are not added across workloads or models.

\begin{table*}[t]
  \centering
  \small
  \caption{Additional measured optimization directions. Positive and negative outcomes are both shown. Tokenization timings come from different nodes; they are not a controlled attribution of the full serving result. The fusion rows concern parts of a model, not whole-model megakernels.}
  \label{tab:app-found}
  \begin{tabular}{@{}p{88pt}p{164pt}p{210pt}@{}}
    \toprule
    Model & Change & Measured comparison \\
    \midrule
    \dsv & Reader/writer threads for engine I/O & Throughput +\caseIoTput\% at concurrency \caseBoundedLowC, with two API servers; increasing the server count was a separate experiment. \\
    \dsv & Faster prompt tokenizer & Encoding p50 \caseEncodeBefore\ms to \caseEncodeAfter\ms at concurrency \caseBoundedHighC; throughput remained within noise. \\
    \dsv & Bounded sliding-window replay & p90 interactivity +\caseBoundedGain\% at concurrency \caseBoundedLowC but $-$\caseBoundedLoss\% at \caseBoundedHighC in same-node proxies. \\
    \dsv & Fused expert GEMMs in a persistent kernel & Cycle +\caseFatCost\us against the drain-fixed kernel pair at 512K context; rejected. \\
    \glm & Attention and MoE in one kernel & Cycle +\glmFusedSlowerUs\us on eight B200 GPUs; instruction-fetch stalls made it slower. \\
    \bottomrule
  \end{tabular}
\end{table*}

\begin{figure*}[ht]
  \centering
  \includegraphics[width=\textwidth]{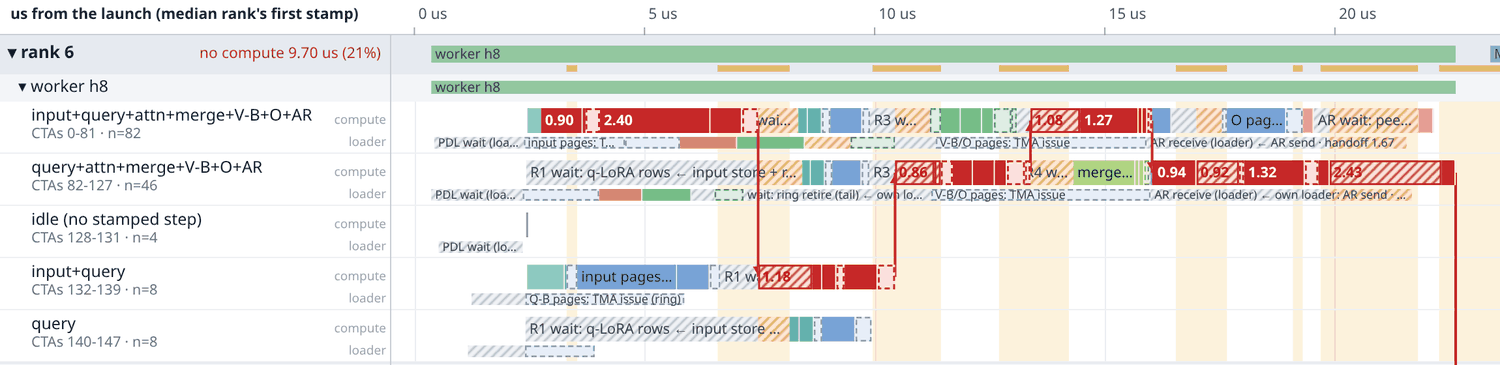}
  \caption{Per-CTA map of one launch of a fused attention kernel in \glm's decode step, on one of eight B200 GPUs at a 524K-token context. Each row holds the CTAs of the kernel that do the same job. Its thick lane shows their compute warps and its thin lane their loader warp. Red marks the critical path, labeled with each segment's length in \textmu s. Hatched segments are waits: gray while the producer is still working, orange after it has finished and while its data is still on the way. Amber bands mark times when no compute warp on the GPU is working. Screenshot of the agents' map viewer.}
  \label{fig:ctamap}
\end{figure*}

\paragraph{A faster GPU is not the only route to faster serving.}
The I/O-thread change kept a stalled API-server pipe from blocking the engine.
The tokenizer change reduced prompt encoding time, which had accounted for a large share of time to first token in some runs.
That share was a diagnosis of the old bottleneck, not the fraction of time to first token removed by the new tokenizer.
Similarly, one version's improvement combined bounded replay with frontend and correctness changes.
Only its separate replay proxies support the replay-only comparisons in the table.

\paragraph{Fusion has to preserve useful parallelism.}
Fusing adjacent expert GEMMs did not help \dsv in our experiment.
For \dsv, the successful pair let the second GEMM's thread blocks exit when their work was exhausted, recovering overlap with the first GEMM.
A fused body was slower than that pair.
These observations motivate testing the execution structure of each model; they do not establish a general ranking of megakernel designs.

\section{Per-CTA maps}
\label{app:ctamap}

A per-CTA map shows what each latency-bound kernel on the critical path waits for, and therefore what kind of fix it needs.
This section explains why node timings are not enough, how the agents build the map, and how a campaign uses it.

Node timings cannot tell a kernel's work from its waits.
At batch one, a kernel on the path often spends part of its time idle.
It may wait for its producer to finish, for the producer's data to arrive, or for a peer GPU's partial sums.
CUPTI records only when a kernel starts and ends, so these waits all look like the kernel's own time.

The map records the phases of every thread block and walks the critical path through them (Figure~\ref{fig:ctamap}).
Each thread block (CTA) writes the GPU's global timer at the end of each phase of its work, such as loading a page or publishing a result.
The GPUs' clocks differ, so the map aligns them by fitting one latency to the matched sends and receives of the all-reduce.
It then walks the critical path backward, from CTA to CTA.
Each wait on the path is charged either to a producer that is still working or to the handoff after the producer has finished.

A campaign uses this split to choose its next change.
A slow producer calls for faster code, and a slow handoff calls for different synchronization.
For \glm on eight B200 GPUs, the walked path is \glmMapPathUs\us per decode step, and the MoE layers take \glmMapMoeUs\us of it.
That campaign maps every promoted version and compares the map with the previous version's.
Each new proposal then names the segment of the path that it cuts and how short that segment can get.
The map only explains a decode step, because the timer writes also slow it; the measurement without them still decides whether a change is kept.

\end{document}